\pdfoutput=1
\documentclass[article,preprints,moreauthors]{Definitions/mdpi}
\usepackage[utf8]{inputenc}
\usepackage{color}
\usepackage{colortbl}
\usepackage{url}
\usepackage{amstext}
\usepackage{graphicx}

\makeatletter

\Title{Self Identification of Time-of-Arrival Tracking Transmitters}

\Author{Sivan Toledo$^{1,2,*}$\orcidA{} and Yuval Birman$^{1}$}

\address{$^{1}$\quad{}Blavatnik School of Computer Science and AI, Tel Aviv
University\\
$^{2}$\quad{}ETH Z{\"u}rich}

\corres{Correspondence: stoledo@tau.ac.il}

\abstract{%
\nolinenumbers
We describe a method that allows wildlife tracking tags to emit a
cyclic sequence of short coded pings, optimized for localization performance,
which allows receivers to identify tags. All the tags emit the same
set of $\ell$ different codes, which we refer to as symbols. Each
tag transmits a different unique sequence of $m$ symbols. The sequence
is transmitted in pings equally-spaced in time, cyclically. Receivers
can identify tags from essentially any short subsequence, which does
not need to be contiguous. Receivers can easily detect identification
errors using slightly longer subsequences. Receivers can also disambiguate
transmissions from two tags that transmit almost simultaneously, without
relying on the timing of pings, which might not be very precise. In
addition, tags can transmit using several inter-ping intervals (appropriate
for different species), and receivers can automatically determine
the inter-ping times. Our method uses a Cartesian code, in which the
low-order bit allows receivers to identify the phase of a subsequence
(that is, when an instance of the cyclic sequence started) and to
disambiguate some of the pings when two tags transmit almost concurrently.
The other bits implement a fountain code that encodes the tag's identifier.
We have implemented the method in the ATLAS wildlife tracking system
and we have verified that it behaves according to our predictions.
The testing includes both a simulator that emits simulated pings from
several tags into a receiver and collects statistics about the receiver's
identification performance, and using a real hardware tag that a physical
receiver is able to identify.}


\let\SF@@footnote\footnote
\def\footnote{\ifx\protect\@typeset@protect
    \expandafter\SF@@footnote
  \else
    \expandafter\SF@gobble@opt
  \fi
}
\expandafter\def\csname SF@gobble@opt \endcsname{\@ifnextchar[
  \SF@gobble@twobracket
  \@gobble
}
\edef\SF@gobble@opt{\noexpand\protect
  \expandafter\noexpand\csname SF@gobble@opt \endcsname}
\def\SF@gobble@twobracket[#1]#2{}
\providecommand{\tabularnewline}{\\}
\newcommand{\lyxdot}{.}

\firstpage{1}
\pubvolume{1}
\issuenum{1}
\articlenumber{0}
\pubyear{2026}
\copyrightyear{2026}
\datereceived{}
\daterevised{ } 
\dateaccepted{}
\datepublished{}

\usepackage{tikz}

\newlength{\circlesize}
\newlength{\circleoffset}

\newcommand{\circled}[1]{%
  \ifmmode\text{\circled{#1}}\else
  \setlength{\circlesize}{\dimexpr\fontcharht\font`A+\fontchardp\font`p+2pt\relax}%
  \setlength{\circleoffset}{\dimexpr\fontcharht\font`A/2-\fontchardp\font`p-\fontchardp\font`p/2\relax}%
  \tikz[baseline=(char.base)]{%
    \node (circle) [
      shape=circle,
      draw,
      minimum size=\circlesize,
      inner sep=0pt,
      line width=0.4pt
    ] at (0,\circleoffset) {};%
    \node (char) [
      inner sep=0pt,
      font=\sffamily\footnotesize
    ] at (0,0) {#1};%
  }\fi%
}

\usepackage{graphicx}

\newlength{\circledheight}   
\newlength{\circledshift}    
\newlength{\circledtrim}     

\newcommand{\circlew}[1]{%
  \raisebox{\circledshift}{%
    \includegraphics[%
      height=\circledheight,%
      trim=\circledtrim{} \circledtrim{} \circledtrim{} \circledtrim{},%
      clip%
    ]{figures/circled-w-#1}%
  }%
}

\newcommand{\circleb}[1]{%
  \raisebox{\circledshift}{%
    \includegraphics[%
      height=\circledheight,%
      trim=\circledtrim{} \circledtrim{} \circledtrim{} \circledtrim{},%
      clip%
    ]{figures/circled-b-#1}%
  }%
}

\makeatother

\begin{document}
\nolinenumbers
\maketitle

\section{Introduction}

Time-of-arrival transmitter localization systems benefit from packet
formats that receivers can recognize but not necessarily identify.
Suppose that each transmitter has a unique 40-bit identifier. The
characteristics of the channel between the transmitter and the receiver
and the power of the transmitter determine the minimal length of a
packet from which the receiver can decode the 40-bit identifier. The
lower the power of the transmitter, the higher the path loss along
the channel, and the higher the power of noise that the channel adds
to the signal, the longer the packet needs to be. Longer packets require
more energy to transmit.

The ATLAS wildlife tracking system~\citep{atlas-accuracy}. uses
transmitting tags that are too small to transmit such identifiable
packets over useful distances. Instead, the system assumes that the
number of active tags is fairly small (10s to 100s, a far smaller
number than the $2^{40}$ space of tag identifiers) and that the receivers
know the packet emitted by each of the active tags. Receivers do not
attempt to identify bits of the packet and to decode from them the
tag's identifier; instead, receivers compare blocks of RF samples
to the samples that a packet from a particular tag would generate
and decide whether the transmission is present in the block of samples
or not. We refer to such packets as \emph{ideographic}, an allusion
to ideographic languages in which each word (analogous to a tag identifier)
is represented by a unique symbol, one of many thousands, that readers
can identify.

Recognizing the transmissions in this way, as opposed to decoding
them to recover identifiers, allows the system to function at signal-to-noise
levels that are much lower than those required to identify the packets,
giving the system a range of several kilometers, even for tags that
emit 8~ms packets at less than 10~mW~\citep{atlas-accuracy,vh-ipsn,WATLAS-system,ToledoScience}.

But relying on recognition of each active tag also has drawbacks.
First, administrators must manage the set of active tags. Not adding
an active tag to the list that receivers search for renders the tag
useless. Leaving inactive tags in the set of tags that receivers search
for degrade their performance and reduces the number of localizations
of active tags~\citep{atlas-accuracy}.

In this thesis we address the following challenge: can we design a
transmission format that will preserve the ability of the system to
operate at very low signal-to-noise ratios and would preserve the
accuracy of localizations (which depends on transmitting high-rate
packets) while also allowing receivers to identify tags?

We answer this question in the affirmative using a somewhat complicated
encoding of tag identifiers and using a careful selection of inter-ping
(or inter-packet) intervals. We rely strongly on the fact that ATLAS
tags transmit periodically, currently every 1, 2, 4, 6, or 8~s. This
allows tags to emit a cyclic sequence of different packets, from a
palette of 32 packets that we refer to as \emph{symbol codes}, that
identifies the tag that emits the packet. That is, all tags in the
new scheme transmit the same 32 packets (one in each ping); a receiver
that collects a sequence of packets from a particular tag can identify
the tag. The ability to identify tags is robust to missing packets
and to multiple tags transmitting at about the same time and at the
same inter-ping interval.

We note that it is also possible to identify transmitters using physical
layer fingerprinting. For example, Aman et al.~\citep{doi:10.3390/s21103534}
show how THz transmitters can be identified using path-loss characteristics.
Chen et al.~\citep{doi:10.3390/s21134362} show how to identify radio
transmitters by fingerprinting the distortion caused by the transmitter's
modulator and power amplifier. In a more recent article, Zheng et
al.~\citep{doi:10.3390/drones8080391} show how to use physical-layer
characteristics to identify ADS-B individual transmitters, used to
identify aerial vehicles, to detect spoofing. Tang et al. develop
another machine learning for exactly the same application, as well
as for identifying WiFi emitters~\citep{doi:10.3390/s25030648}.
Mobasseri and Lulu present a different approach to identify a transmitter
from statistical properties of raw samples of its signal, an approach
based on the Whitening Transform~\citep{doi:10.3390/s25030648}.
These fingerprinting approaches are appropriate when we have no control
over the contents of transmissions, and is more fragile than the approaches
that we investigate in this article, which require transmitter cooperation. 

The rest of this article is organized as follows. The next subsection
provides essential background on ATLAS, required to understand the
problem that we solve in this article. The section that follows clearly
specifies the goals of this research. Section~\ref{sec:Materials-and-Methods}
describe the new methods that our article proposes. Within hte Methods
section, Subection~\ref{sec:Design-Space-and} describes the design
space, which includes both the use of data packets that contain the
transmitter's identifier, and the use of a sequence of symbol transmissions
to identify the transmitter. Subsection~\ref{subsec:simple-encoding}
analyzes simple symbolic encodings and their flaws. The following
subsection presents a formal model that distinguishes between inadequate
solutions (like a simple symbolic encoding) and adequate solutions.
The specific solution that we propose is described in Subsection~\ref{sec:disambiguation-and-prime-periods}
and implementation and integration into ATLAS are described in Subsecion~\ref{sec:Implementation}.
Section~ describes results of experiments that demonstrate the effectiveness
of our new method, Section~\ref{sec:Discussion} discusses two possible
enhancements, and Section~\ref{sec:Conclusions} describes our conclusions
from this research. 

\subsection{Technical Background}

\subsubsection{ATLAS Systems\protect\footnote{The text in this section is based on the ATLAS User's Guide~\citep{ATLASUsersGuide}.}}

\begin{figure}
\begin{centering}
\includegraphics[width=1\textwidth]{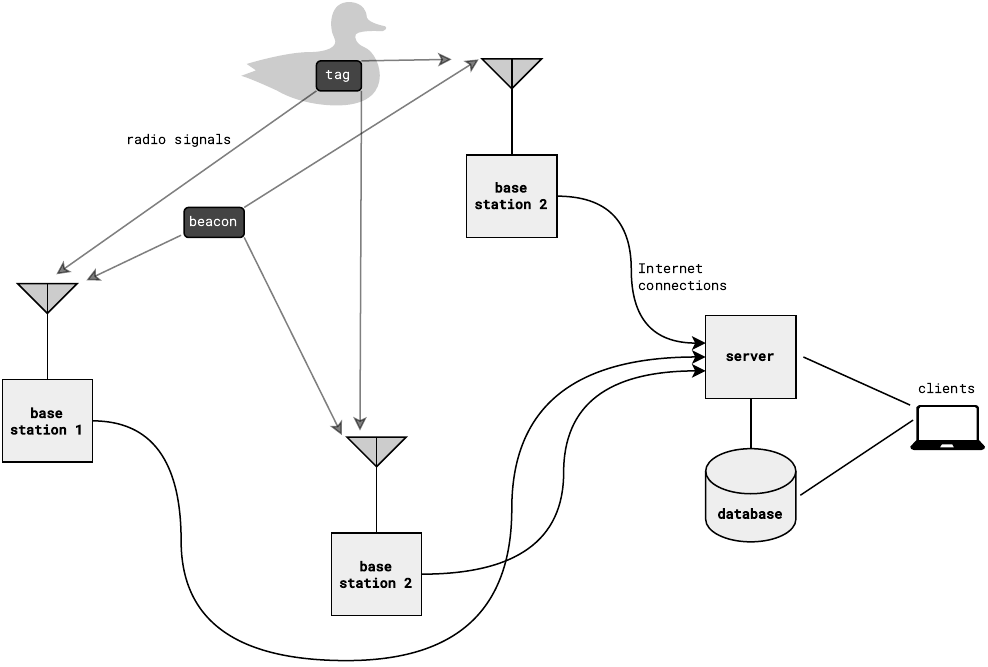}
\par\end{centering}
\caption{\label{fig:atlas-system-structure}The main components of an ATLAS
system.}
\end{figure}

ATLAS systems consist of several components, shown in Figure~\ref{fig:atlas-system-structure}:
\begin{itemize}
\item \emph{Tags} are miniature radio transmitters attached to wild animals
transmit periodic radio packets or pings~\citep{modulation,TagsEDERC2014,vh-ipsn}.
We will explain later the structure of the pings, which is part of
the focus of this article.
\item \emph{Base stations} are radio receivers that detect transmission
of tags and estimate the time of arrival of these transmissions. They
send this information to a server, usually almost immediately (at
real time), and usually through Internet connectivity. We refer to
these reports as \emph{detections}.
\item \emph{Beacons} are tags fixed at known locations. They allow ATLAS
to synchronize the clocks of base stations. Many of the details of
the time synchronization are irrelevant for this article (see~\citep{atlas-accuracy,TalAvinariMSC}
for the full details), but one detail is important: every base station
needs to be well within the detection range of at least one beacon,
ideally two, in the sense that their pings are almost always detected
by the base station, and with a good signal-to-noise ratio (SNR).
\item A primary \emph{server} collects detection reports from the base stations;
it can also compute localizations (location estimates) and store detections
and localizations in a database. Other important tasks of the server
are to inform base stations that have not reported detections of a
tag that another base station has detected the tag (and exactly when),
and to perform coarse time synchronization of the clocks of base stations
when these clocks are not accurate enough (again, more on that later).
A system can have additional servers which are irrelevant for this
article.
\item A \emph{database} (or multiple databases) that stores localizations
and detections. The details are irrelevant to this article. 
\item ATLAS data can be accessed by clients (laptops, desktops, smart phones,
and tablets). The details are irrelevant to this article. 
\end{itemize}

Not all the pings from a tag are detectable by every base station,
and not all detectable pings are actually detected. A ping can be
undetectable because a tag is too far away from the base station or
because something obstructs the path between the tag and the base
station, such as a hill, or earth and rock when the tag is in a cave
or burrow. In certain cases described below, interference between
pings from two tags transmitting at about the same time might cause
one of both of the pings to be undetectable. We refer to the first
detectable ping of a tag at a basestation after a period of several
minutes in which no ping was detectable as an \emph{appearance} of
the tag (at that base station). Appearance events also occur when
a base station starts operating after a failure.

A base station may fail to detect a detectable ping due to its limited
computational power. We explain below why and when this happens. Briefly,
this happens mostly in the first pings after the appearance of a tag.
We refer to the undetected pings after the appearance of a tag as
an \emph{acquisition delay}. 

Acquisition delays and other failures to detect detectable pings degrade
the performance of ATLAS systems and should be minimized to the extent
possible.

\subsubsection{\label{subsec:ATLAS-Pings}ATLAS Pings}

ATLAS tags are highly configurable; in this section we describe the
typical configurations that are widely used, but the reader should
keep in mind that almost every numeric parameter can be changed.

Tags transmit periodic pings every 1, 2, 4, 6, or 8 seconds. The time
between the beginning of consecutive pings that a tag transmits is
controlled very tightly, because the scheduler in base stations depends
on this time interval. We refer to this interval informally as the
\emph{inter-ping interval}. The variation is usually 0.1~ms or less
(some tags perform worse to save weight, but even they are accurate
to within about 1~ms or so).

The pings transmit packet containing a binary code with 8192 bits
at a rate of about 1~Mb/s, so pings last about 8~ms. Most ATLAS
tags use frequency modulation, referred to as frequency-shift keying
(or FSK). That is, bits with value 1 are represented by one frequency
that the tag transmits, and bits with value 0 (or $-1$) are represented
by another frequency. Some experimental tags use phase-shift keying
(PSK), but since high-data-rate binary PSK is not supported by the
integrated circuits that ATLAS tags are built around, most tags transmit
FSK packets. 

The fundamental tradeoffs in packets used for time-of-arrival localization
are as follows:
\begin{itemize}
\item The more accurate the time-of-arrival estimates that base stations
compute, the more accurate the localizations.
\item The accuracy of the time-of-arrival estimates scales with the number
of transitions between 0 and 1 in a packet. In a pseudorandom packet
of 8192 bits, the expectation of the number of transitions is about
4096. A packet with 16~k bits would improve accuracy and a packet
with only 4~k would degrade it (in both cases by about a factor of
$\smash{\sqrt{2}}$). 
\item The accuracy of the time-of-arrival estimates improves with the SNR
ratio of the received signal. One way to improve SNR is to emit more
power from the transmitter, but since tags are severely energy constrained,
they transmit at only about 10~mW. There are often also regulatory
constraints on how much power tags can emit. Another way to improve
the SNR is to transmit each bit longer. If we fix the number of bits
but each bit lasts more time (e.g., we transmit at 0.5~Mb/s, not
1~Mb/s), we again expend more energy, which is not a good fit for
this application. In addition, the spectrum occupancy of each tag
increases, causing tags to interfere more with each other. 
\item High data-rate packets spread the transmission over a wider frequency
band. There are regulatory constraints for how much bandwidth tags
are allowed to consume. The integrated circuits that tags are built
around also limit the data rate (but the limit for today's hardware
is around 4~Mb/s, not 1~Mb/s).
\item The number-of-transitions and the bit duration effects do not cancel
each other exactly. If we keep the total packet duration and the emitted
power fixed, slower packets with fewer bits are easier to detect reliably
but generate worse time-of-arrival estimates than fast packets with
more bits. ATLAS uses 8~Mb/s packets that are essentially as fast
as possible given regulatory constraints, emphasizing time-of-arrival
accuracy.
\item Time-of-arrival estimates for FSK packets are worse for PSK packets
with the same power and data rate.
\item PSK packets require more compute efforts in base stations, especially
at low SNRs, when the ability to reliably detect the packet is marginal.
\item When two FSK packets are received simultaneously or with a significant
overlap in time by a base station, it will normally detect only one,
the one with the better SNR. When two pseudorandom PSK packets are
received simultaneously or with a significant overlap, the base station
can detect both, and the impact of the other on the SNR is small.
\item An FSK packet and its inversion can be detected at no additional computational
effort (relative to the detection of the packet). Tags can easily
transmit an inverted packet ($1\leftrightarrow-1$) and can use this
to encode one bit of information with every ping. Base stations record
whether the packet was inverted. The field that conveys this information
is called the \emph{sign} of the ping.
\end{itemize}

\subsubsection{Ideographic Packets versus Data Packets}

\begin{figure}
\begin{centering}
\includegraphics[width=1\textwidth]{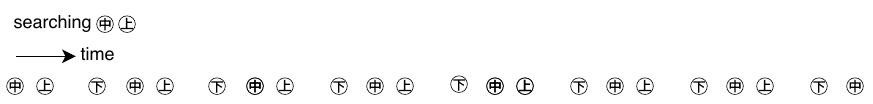}
\par\end{centering}
\caption{\label{fig:ideographic-2s-2s-2s}Timeline showing periodic transmission
of ideographic packets by 3 tags. A base station that searches only
for two, \circleb{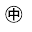} and \circleb{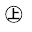}, never detects the third,
\circleb{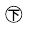}. }
\end{figure}
ATLAS packets are ideographic, in the sense that transmitted packets
contain pseudo-random sequences of bits that are known to the base
stations. To detect a transmission from a tag, the base station performs
cross correlation between samples of the radio spectrum (radio-frequency
or RF samples), or samples of a frequency-modulation demodulator,
with synthetic samples of the packet that the tag is known to transmit.
The process is similar in principle to the way that the human eye
and brain classify letters in a printed text: we recognize the letter
'x', we do not identify it from small building blocks (like a single
intersection between line segments, like segments at approximately
45 degrees, etc.). Figure~\ref{fig:ideographic-2s-2s-2s} shows a
timeline containing periodic transmission of three ideographic packets,
denoted \circleb{center}, \circleb{top}, and \circleb{bottom} (middle,
top, and bottom in Japanese and Chinese). A base station that only
performs cross correlation with the first two will never detect the
third. 

In contrast, wireless data protocols, like WiFi and Bluetooth, transmit
data packets, in which the receiver can identify each bit, or each
symbol in a non-binary alphabet. (Even these protocols use a known
fixed pattern called a synchronization pattern, essentially an ideogram,
in the beginning of each packet, to mark the beginning of the packet.)

The advantage of data packets over ideographic packets is that a fixed
amount of computational effort at the receiver (base station) is required
to decode a huge number of different packets that the transmitter
might encode. With ideographic packets, the effort at the receiver
scales linearly with the number of different packets that might be
transmitted.

On the other hand, data packets require much better SNR, which can
be achieved either using high transmit power, or long bit duration.
The first is impractical for ATLAS tags due to energy and regulatory
constraints, and the second would significantly degrade the accuracy
of time-of-arrival estimates. 

Therefore, ATLAS transmits ideographic packets. Since we want the
packets to be easily distinguishable and the time of arrival to be
easy to estimate accurately, we use pseudo-random packets, which have
low cross- and auto-correlation. More specifically, each ATLAS code
(an ideogram) is a pseudorandom binary sequence obtained using a fixed
pseudorandom number generator (RNG) initialized with a different seed.
The seeds are 64-bit long but ATLAS always uses 40-bit seeds (which
have a particular decimal structure that makes it easy to manage the
codes).

\subsubsection{Variations Not Covered}

In fact, ATLAS tags can transmit both ideographic and data packets,
they can interleave them in complex ways, and they can switch between
multiple inter-ping intervals~\citep{vh-ipsn}. However, these features
are not widely used, so we focus on simple periodic ideographic packets
in this article.

\subsubsection{Cross Correlation of Ideographic Packets}

This section explains constraints of the signal-processing algorithms
that ATLAS base stations use. These constraints have no harmful effects
when each tag emits a different pseudorandom ideographic packet, but
they are important in other settings.

The inter-ping interval of ATLAS tags is always longer than a block
of RF samples on which a base station performs a cross-correlation
signal-processing task. This has an important implication: the ping
may be represented in the packet, wholly or partially, in the block
of samples. Therefore, the cross correlation of the samples (or the
demodulated samples, for FSK tags) with the synthetic replica of the
ping generates at most one magnitude peak in the cross-correlation
output, at the sample closest to the start of the packet. The width
of this peak is equal to two bit durations. (This description is slightly
simplified, because there are other peaks associated with auto-correlation
of the packet with itself, but they are very low in long pseudorandom
packet so we ignore them here.)

ATLAS base stations use this observations in two ways. First, they
search for the maximum of the magnitude of the cross-correlation output
and consider only this point in time as a potential detection of the
packet. Second, they assume that samples beyond a bit duration from
that maximum represent noise, coming from other emitters (including
other ATLAS codes) or noise in the receiver itself, or auto-correlation,
which is assumed to be negligible. The fact that these samples represent
noise is used in the SNR estimation algorithm. 

If multiple tags can emit the same packet, a block of RF samples might
contain two or more copies of the same code, emitted by different
tags, so all the large peaks should be reported. Also, samples more
than one bit duration away from a peak might not represent noise but
correlation with another copy of the same code. This impacts the SNR
estimation.

\subsubsection{\label{subsec:base-stations-scheduler}ATLAS Base Stations (Receivers)\protect\footnote{The text in this section is partially based on text from~\citep[Section~2]{ATLAS-DSP-GPU-CCPE}.}}

A sampling radio receiver in each base station sends a continuous
stream of complex RF samples, usually at 8, 8.33, or 10~Ms/s, to
a computer. The samples are placed in a circular buffer. A scheduler
repeatedly extracts a block of samples from the buffer and processes
it to detect one or more ideographic codes.. The circular buffer is
large. It allows for processing delays of more than 10~s; this simplifies
the scheduler and the signal-processing code considerably relative
to in-order stream processing with hard deadlines. 

Each block of samples becomes the input of a signal-processing task,
together with a list of ideograms (codes). The task is handed to a
signal-processing engine, whose task is to to detect which of the
codes appear in the block of samples and if so, to estimate the precise
(sub-sample) time of arrival of each packet, to estimate the (relative)
power of the packet, and to estimate a signal-to-noise ratio of the
packet. The computational cost of the signal processing engine on
a block of $n$ samples and $m$ codes is $\Theta(mn\log n)$. Splitting
the task into separate tasks, one for each code, incurs the same asymptotic
cost but about 3 times more expensive for large $m$. 

The current scheduler makes several important assumptions:
\begin{enumerate}
\item Each tag transmits a particular code (ideogram) at a particular inter-ping
interval (the actual assumption is weaker but this is irrelevant to
this article).
\item The scheduler knows both the code and the interval.
\item The scheduler knows which tags might be transmitting near the base
station. (This list is typically initially the same for all the base
stations in an ATLAS system, but can evolve; see below for more details.)
\end{enumerate}
The scheduler creates two kinds of tasks for the signal-processing
code. \emph{Searching} (or acquisition) tasks process blocks of 100~ms
and try to detect packets from all the tags that have not been detected
in the past few minutes. The 100~ms overlap by a bit more than 8~ms,
to ensure that on a base station powerful enough to search in all
the RF samples, each transmitted code is fully contained within a
block of samples (truncated transmissions have reduced SNR, which
can lead to failure to detect them and to low accuracy of the time-of-arrival
estimate). This set of tags is called the \emph{search set} . It can
consist of over 100 tags. 

Once a tag is detected in a searching task, the scheduler starts to
track it. It removes it from the search set and inserts the tag into
another set, called the \emph{track set}. The scheduler aims to process
the next transmissions of the tag using small blocks of RF samples,
normally 12~ms long, that start 2~ms before the anticipated start
of the next ping and that end 2~ms after is it supposed to end. The
2~ms margins are designed to ensure that the next ping is fully contained
in the block of RF samples even if the tag transmits a bit early or
a bit late. Tracking tasks process only one code, because the block
of RF samples is centered around the anticipated transmission time
of one tag. 

A base station that fails to detect a tracked tag for a few minutes
moves the tag back to the search set. This can happen when an animal
leaves the coverage area of the base station or enters a burrow or
cave blocking the RF path to the base station.

Normally, the scheduler allocates 50\% of the processor’s time to
searching and 50\% to tracking, in an amortized sense, simply to avoid
starvation of one of one type. But if one of the queues is empty,
all the processing resources are devoted to the other queue.

The scheduler is currently sequential and bi-monotonic. It is sequential
in the sense that it generates one task at a time and performs it
to completion, using multiple cores or using a CUDA-capable GPU if
one is available. It is bi-monotonic in the sense that searching tasks
process blocks of RF samples with increasing start times, and that
tracking tasks process RF samples with non-decreasing start times.
However, there is no particular time ordering between searching and
tracking tasks (hence bi-monotonic and not monotonic).

\begin{figure}
\begin{centering}
\includegraphics[width=1\textwidth]{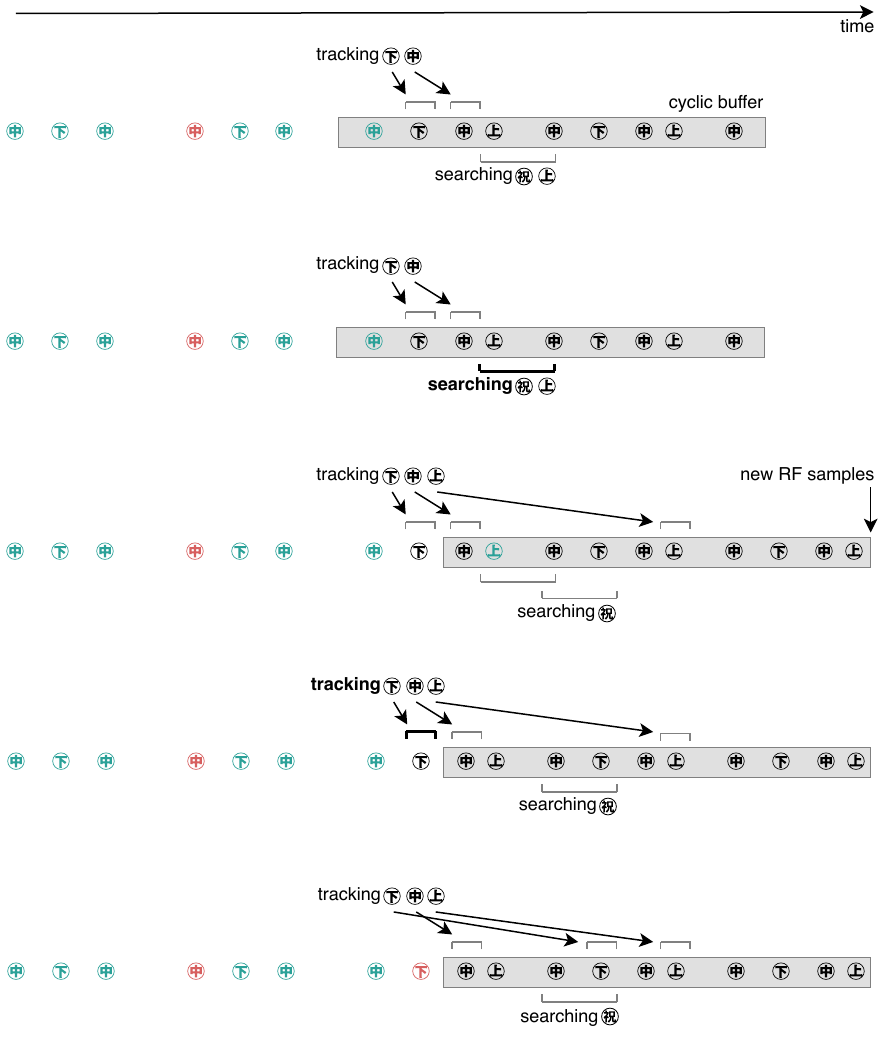}
\par\end{centering}
\caption{\label{fig:ATLAS-Scheduler}An illustration of the actions of the
scheduler. Rows represent actions (steps) that the scheduler takes
over time. Within each row, events are ordered from left to right.
Each circled ideograph represents a received ideographic ping from
a tag. Detected pings are shown in teal/green, missed ones in red,
and pings represented in the buffer but not yet processed in black.
In the second row the scheduler decides to search. Searching detects
the tag \circleb{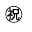} (blessing). The next line shows the results
of searching: the ping has been detected and \circleb{blessing} is
now being tracked. In the fourth row the scheduler decides to track
\circleb{bottom}, but its anticipated ping is no longer in the buffer,
so it is marked as missed in the next line and the anticipated next
ping moves forward in time.}
\end{figure}
The behavior of the scheduler is illustrated in Figure~\ref{fig:ATLAS-Scheduler}.
Each row in the figure depicts the state of the scheduler at a particular
time and, in most rows, also a decision made by the scheduler. Within
each row, events are ordered from left to right. Each colored square
represents a received ping from a tag; the color represents the tag
(code). The horizontal span of the square represents a span of time
(samples) in which the ping was received. In the top line, the base
station has already successfully detected the six pings of the orange
tag and the three of the blue tag shown to the left of the cyclic
buffer. The check marks indicate that these pings were successfully
detected. The track set consists oft the orange and blue tags, and
the scheduler correctly predicts their first unprocessed pings, which
are currently stored in the buffer. The buffer also contains one detected
ping of the orange tag that is still stored in the buffer, as well
as additional transmissions of the orange, blue, and purple tags.
New RF samples are stored at the front (right end) of the buffer and
when that happens, the oldest samples (leftmost in the buffer) are
discarded.

The second row represents the next action of the scheduler: it decides
to search and processes the range of samples shown by the bracket
below the buffer. This range contains pings of the orange and blue
tags, which are not in the search set, and a ping of the green tag,
which the task does search for. The third row shows the outcome of
searching. The ping of the green tag was detected, so it is checked.
This caused the green tag to move from the search set to the tracking
set. The scheduler correctly predicts its next transmission time.
Also, searching moves forward, with a 10~ms overlap with the previous
span. While the searching task was processed, new samples have arrived
in the buffer and old ones discarded. The fourth row indicates the
next action of the scheduler. It decides to serve the tracking queue,
and within that queue it processes the oldest ping. In the figure,
it is a ping of the blue tag, which is no longer in the buffer. The
bottom row shows the outcome of the scheduler’s action: the missed
ping is marked as such (with an ’x’) and the prediction of the next
ping of the blue tag is advanced by its inter-ping interval, to a
ping that is currently still in the buffer.

The scheduler is not monolithic. It consists of a loop that constructs
signal-processing tasks, executes them, and processes the results,
and of a per-tag data structure called a \emph{tracker} whose role
is to anticipate the characteristics of the next ping of the tag.
As part of processing the outcome of a task, the main loop notifies
the tracker of the result. Possible outcomes include detection of
the tag in searching mode, in tracking mode, failure to detect in
tracking mode (SNR is too low) or not having the RF samples in the
buffer. The main loop also reports the precise detection time, the
code, and the sign that were detected. The tracker reports back the
next anticipated ping time and the code that it expects the tag to
transmit. Different tags can be associated with trackers of different
types (Java classes). Some are very simple but some are sophisticated
and can track tags that switch between two inter-ping periods, for
example.

\subsubsection{Base Station Throughput Limits and Server Assists}

The signal-processing tasks that ATLAS base stations perform are computationally
expensive, so base stations may be unable to cope with all the tasks
they need to perform. ATLAS was designed so that throughput limits
cause graceful degradation, not catastrophic failure, and it incorporates
two mechanisms that mitigate the degradation to some extent. 

The throughput limit always manifests itself in the same way: the
scheduler requests a block of samples, but by the time it is requested,
it is no longer in the buffer. When this happens in a searching task,
detectable pings present in the block will not be detected. In most
cases they will be detected from later pings, but with an acquisition
delay. When this happens in a tracking task, that base station will
not detect the ping, will not produce a time-of-arrival estimate for
it, which may prevent localization or may degrade the accuracy of
localization based on detections by other base stations.

ATLAS contains mechanisms to estimate the fraction of RF samples that
a base station searches in, called the \emph{searching coverage},
and to estimate the fraction of anticipated pings for which the corresponding
RF samples was processed, called the \emph{tracking coverage}. 

\begin{figure}
\begin{centering}
\includegraphics[width=0.75\textwidth]{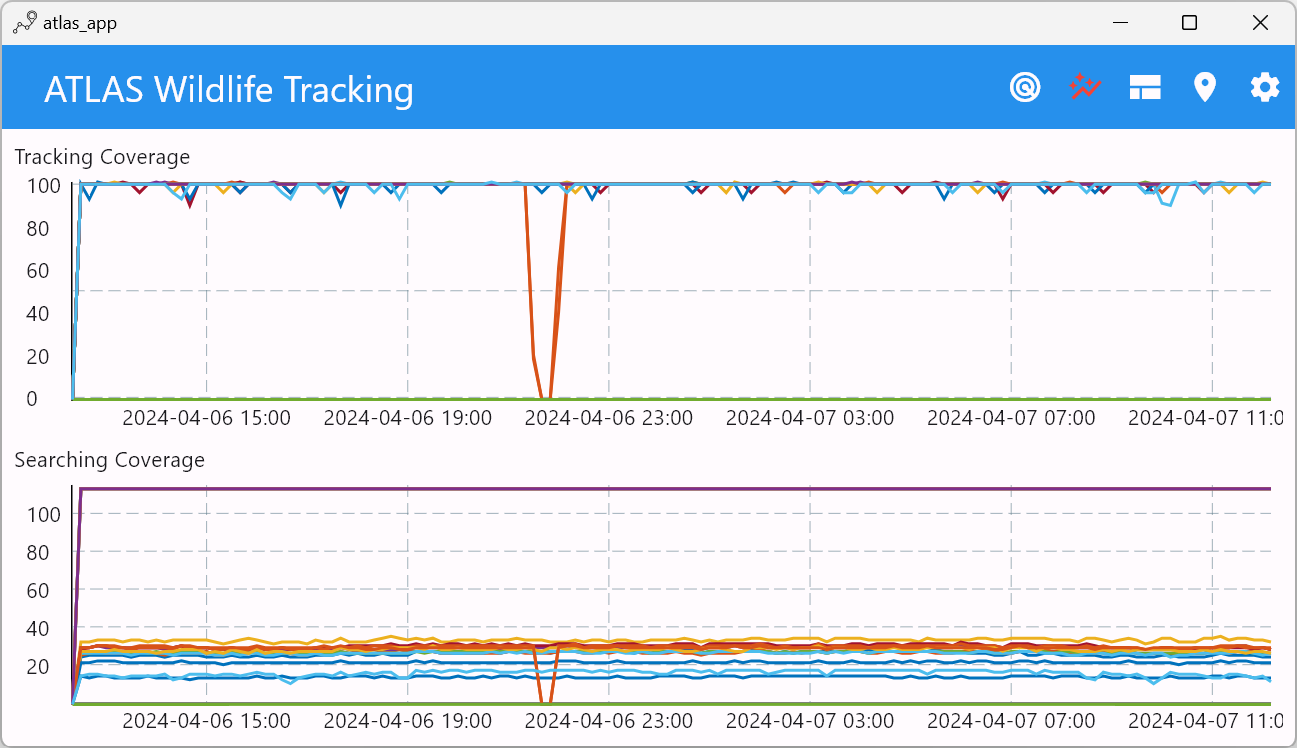}
\par\end{centering}
\caption{\label{fig:searching-tracking-coverage-graphs}Graphs showing the
tracking and searching coverage of base stations in an ATLAS system
over 24 hours. The graphs are from an interactive application that
is used to manage ATLAS systems. See the text for details of the searching
and tracking coverage metrics.}
\end{figure}
Figure~\ref{fig:searching-tracking-coverage-graphs} presents graphs
that show the searching and tracking coverage of base stations in
an ATLAS system over 24 hours. Each base station is represented by
a line in a different color. The tracking coverage of most base stations
is close to 100\%, implying that the base stations did not reach the
throughput limit for tracking. The small occasional drops are most
likely restarts of the software, that cause pings to be missed for
a minute or so (the drops are small due to averaging in the graph).
The dramatic drop in one base station is most likely due to a hardware
reset of the computer, and the base station with tracking coverage
near zero was probably down for most of the 24 hours.

The searching coverage is more varied. Most of the base stations have
coverage between 20\% and 40\%. These are fairly powerful desktop
computers with modern Intel processors, but they still experience
a throughput limit when searching for dozens of tags. The base stations
with coverage slightly above 100\% have a desktop GPU that increases
the throughput dramatically. The coverage is higher than 100\% due
to the overlap between blocks of RF samples in consecutive searching
tasks.

Searching coverage is directly related to the expected acquisition
delay. A base station with a searching coverage of 33\%, say, detects
in searching mode each detectable ping with a probability of 33\%,
so its expected acquisition delay is 2 pings. On average, the base
station misses the first 2 detectable pings and detects the third.

The server of an ATLAS system helps base stations mitigate the effects
of their limited throughput. 

First, the server sends detection messages of a tag to base stations
that have not recently sent detections of that tag to the server.
This reflects the assumption that the reporting base station may have
been the first to detect the tag when it entered the coverage area
of the system, or when the tag started to ping, and that the others
have not detected that ping due to their limited throughput. The base
stations process these detection reports from the server by moving
the tag from the search set to the track set. They now know when to
anticipate the tag's next ping, so they can track it even though they
have not detected its pings themselves. When a tag appears simultaneously
at $k$ base stations, this mechanism reduces the acquisition delay
by a factor of $k$, because the schedulers are independent.

Second, when a tag is detected, the server knows at least approximately
where it is. If the tag's pings have been localized, the server knows
fairly precisely where the tag is. If the pings have not been localized,
perhaps because only one or two base stations receive it, the server
knows that the tag is within the radio coverage area of the receiving
base station, abstractly an intersection of disks. Either way, the
server can send special do-not-search messages to base stations that
are clearly too far to detect the tag. Base stations respond to such
messages by removing the tag from their search set, thereby improving
their searching coverage of other tags. These do-not-search messages
have an expiration time, based on an upper limit on the maximum velocity
of the animal carrying the tag. 

\subsection{Goals}

The research reported in this article had a main goal and a secondary
goal.

The main goal of the research was to have ATLAS base stations determine
automatically which tags ping nearby and how to track them. Recall
that currently, ATLAS base stations rely on a list of tags that operate
within an ATLAS system. The list is maintained by an administrator.
Failure to add a tag that has been deployed causes failure to detect
its pings. Leaving in the list a tag that no longer pings, or adding
a tag that will ping in the future but does not currently ping, needlessly
stresses the throughput of base stations.

In addition, having base stations automatically determine which tags
ping nearby allows base station deployed by one Ecology research group
(one ATLAS system) detect tags that were deployed by another group
with the intent to track them at another ATLAS system. As ATLAS systems
become more numerous, there are sometimes systems that are close enough
for animals to move between. It would be useful to detect such movement
and track such animal by any ATLAS system whose base stations can
receive their pings.

A secondary goal of the project was to reduce or eliminate acquisition
delays, caused by the limited throughput of base stations. Acquisition
delays can be reduced or eliminated using base stations with GPUs
(as shown in~\citep{ATLAS-DSP-GPU-CCPE,YanivRubinpurMSC} and in
Figure~\ref{fig:searching-tracking-coverage-graphs}), but this increases
cost, complexity, and power consumptions. (Base stations with NVIDIA
Jeston modules, which combine a CPU and a GPU, can achieve high throughput
and low power consumption, but they are difficult to procure and set
up, and not particularly inexpensive.)

We classify this goal as secondary because in typical ATLAS systems
that need to track up to about 100 tags, the effect of acquisition
delays is usually small. However, in large systems with 100s of tags
(that might operate in different areas of the system or at different
times) the fraction can be higher and the utility of addressing this
goal would be higher.

We note that allowing one ATLAS system to track tags tagged in a nearby
system by adding the other system's tag to the static list of tags
that might ping nearby is possible but exacerbates this problem. 

\section{\label{sec:Materials-and-Methods}Materials and Methods}

\subsection{\label{sec:Design-Space-and}Design Space and Tradeoffs}

\subsubsection{Data Identification Packets}

One way for tags to announce their identifier is to emit data packets
that base stations can decode and that contain the identifier. Such
packets are extremely common in radio protocols such as WiFi, Bluetooth,
and so on, and the tags are designed to send (and receive) them. Such
packets usually include a preamble designed to help the receiver adjust
its gain and estimate symbol timing, a fixed synchronization word
designed to help receivers determine the symbol at which the data
section of the packet begins, data, sometimes encoded in an error-correction
code, and often an error-detection section. The radio transmitters
and transceivers that ATLAS tags and similar tags use can emit data
packets with binary symbols or 4-valued symbols. 

The ability of a receiver to detect and correctly decode such a packet
depends on its ability to correctly estimate the value of most symbols
(it also needs to be able to determine the symbol timing, but this
is usually easier). For example, a receiver that experiences a bit
error-rate (BER) of 0.1\% will be able to correctly decode most 100-bit
packets. A good error-detection code will allow it to reject most
packets in which it incorrectly estimated the value of one or more
bits. If the protocol uses an error-correction code to encode 50 data
bits in a 100-bit packet, the receiver will be able to decode even
more packets correctly.

However, the requirement that the receiver be able to decode a certain
fraction of the symbols in a packet produces an energy-range tradeoff.
If the tag invests in each packet the same energy it invests in an
ATLAS packet, receivers will only be able to detect and decode data
packets at short range. That is, a tag can be too far from the base
station for it to decode its data packets, but still with detection
range of its ATLAS packets, which are detected using cross correlation
on 8192 bits (that is, packets whose contents the receiver knows,
as opposed to data packets whose contents it does not know). 

Data packets with a shorter effective range do not really allow tags
to announce their identifier to base stations. 

To emit data packets with a range similar to that of ATLAS packets,
tags must invest more energy in each symbol. This can be done by transmitting
the symbol longer, or at a higher power. The overall energy invested
in each data packet will need to be significantly higher than that
invested in ATLAS packets. 

Investing a lot of energy in data packets may be infeasible due to
two types of constraints, and it also reduces the utility of tags.
One constraint is regulatory. It may be (and often is, at the license-free
frequency band that ATLAS uses) illegal to transmit at high power
levels, and it may be illegal to transmit long packets often~. The
other constraint is technical. Tags may be unable to transmit at high
power levels, and even at low power levels, tiny batteries may be
unable to support long transmissions. Even if these constraints do
not prevent tags from emitting sufficient energy to announce their
identifier at long ranges, the energy expenditure reduces the number
of ATLAS pings that a tag can emit using a given primary battery and
hence reduces its utility.

The fraction of energy a tag uses to emit data packets can be reduced
by transmitting them infrequently. But this also reduces the utility
of tags, since ATLAS pings transmitted between the appearance of a
tag and the reception of its data packet cannot be detected and localized.

In summary, data packets are a simple solution, but achieving ATLAS-like
range and rapid identification requires that tags invest a lot of
their battery's energy in transmitting these packets, thereby reducing
their utility. Also, regulatory and technical constraints may block
the ability to achieve ATLAS-like range for data packets. 

Can tags announce their identity using ATLAS packets instead? The
next section explores this question.

\subsubsection{\label{subsec:simple-encoding}Tag Identification Using a Simple
Symbolic Ping Encoding}

Another way for tags to announce their identifier is to encode each
identifier with a string of numerical digits, or \emph{symbols}, and
to associate each symbol with a specific pseudorandom code. Tags can
then transmit cyclically a string of symbol pings that represent their
identifier. 

We motivate and explain this idea using a simple encoding. This encoding
has some defects that we correct later, but it is useful for understanding
the key idea.

For example suppose that identifiers can be represented by 9 decimal
digits (in practice in ATLAS, tag identifiers are represented by 12
decimal digits, but our examples use 9 to simplify the presentation).
A tag whose identifier is 972001034 can emit a ping denoted \circleb{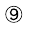}
representing the digit 9, than a ping denoted \circleb{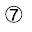} representing
the digit 7, and so on. 

\begin{figure}
\begin{centering}
\includegraphics[width=1\textwidth]{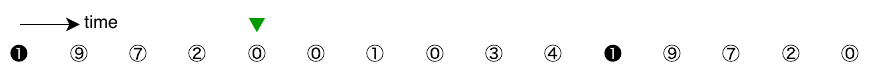}
\par\end{centering}
\caption{\label{fig:start-1s}Pings, each represented by a circled digit or
letter, emitted by tag 972001034, to announce its identifier. Time
flows from left to right, and the equal distances between circles
represent a fixed inter-ping interval, say 1s. The green arrow represents
the appearance of the tag (the first detectable ping by a particular
base station).}
\end{figure}

This does not quite work, because if the string of digits is transmitted
cyclically, cyclic permutations of 972001034 are all indistinguishable.
A simple way to resolve this is to use a non-numerical code, which
we refer to as a \emph{start symbol}, denoted \circlew{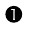}, to mark
the beginning of the string, as shown in Figure~\ref{fig:start-1s}.

In essence, we replace the ideographic codes that each uniquely identify
a tag with a string of numeric and non-numeric (start) symbols.

How can base stations identify tags whose identifier is encoded in
this way? Let us assume for now that all tags have the same known
inter-ping interval. A base station can search for all the codes used
to represent identifiers. When it detects the appearance of a tag,
say the ping \circleb{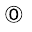} marked by the green arrow in Figure~\ref{fig:start-1s},
it notes the digit and the detection time, but it cannot determine
the identifier of the tag. It keeps searching for symbol codes (or
tracks them at anticipated ping times, but correlating with all symbol
codes since it does not know which code the tag will emit next). It
associates all the symbols detected at the inter-ping interval with
the same yet-unknown tag. Once the sequence contains 10 consecutive
symbols, the base station shifts the sequence cyclically so that the
start symbol appears first, strips it, and obtains the identifier
of the tag.

The repeated transmission of the tag embodies a simple error-correction
code. Erasures (missed detections) can be handled by filling in the
symbol that appears in the next cycle. Misclassified symbols can be
detected by recording 3 or more repetitions of the cycle and using
majority voting. Both of these mechanisms are not particularly efficient
error-correction mechanisms, but they do work. 

\begin{figure}
\begin{centering}
\includegraphics[width=1\textwidth]{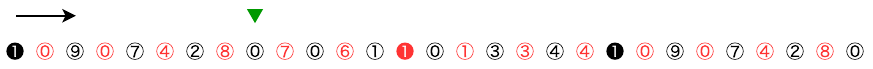}
\par\end{centering}
\caption{\label{fig:start-1s-1s}Two tags transmitting their identifiers using
the same encoding and using the same inter-ping interval. When pings
are well-separated in time, a base station can decode both identifiers.
}
\end{figure}

When a base station receives pings from two or more tags that transmit
at the same inter-ping interval, and the pings are well separated
in time, the base station can easily recover all the identifiers.
Consider, for example, the sequence of symbol pings shown in Figure~\ref{fig:start-1s-1s},
from two tags, 972001034 and 134004876. The receiver can easily group
the detections from the two tags into sequences that it then decodes
using the known inter-ping interval.

\begin{figure}
\begin{centering}
\includegraphics[width=1\textwidth]{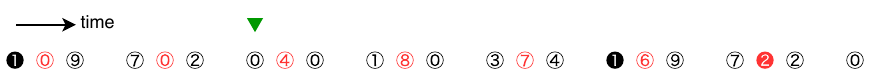}
\par\end{centering}
\caption{\label{fig:start-1s-2s}Two tags transmitting their identifiers using
the same encoding and using different inter-ping intervals. The encoding
uses a unique start symbol for each inter-ping interval, $\circlew{1}$
for the short one, say 1s, and \circlew{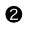} for 2s. }
\end{figure}

Multiple inter-ping intervals can be handled using unique start symbols
for each interval. Suppose 972001034 pings every second and that 134004876
pings every 2s, as illustrated in Figure~\ref{fig:start-1s-2s}.
The base station can collect time stamped detections until it encounters
a start symbol. The start symbol \circlew{1} indicates that the
tag pings every second. The base station scans back in time the stored
detections and extracts the previous detections of that tag. It then
continues to monitor for pings 1s apart. The start symbol \circlew{2}
indicates that the tag pings every 2s. 

\begin{figure}
\begin{centering}
\includegraphics[width=1\textwidth]{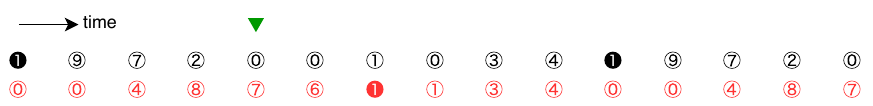}
\par\end{centering}
\caption{\label{fig:start-1s-1s-simultaneous}Two tags that ping at the same
inter-ping interval and at the same times or almost the same times.
The vertical separation between the symbols is for clarity only; the
base station detects both at the same time (or in some cases detects
one of the two) and cannot reliably partition the symbols into two
sequences.}
\end{figure}

Unfortunately, this simple encoding cannot decode identifiers of tags
that ping simultaneously. Consider the situation illustrated in Figure~\ref{fig:start-1s-1s-simultaneous},
where two tags ping at about the same times. When the pings are too
close in time to reliably partition them into two sequences, the base
station cannot decode the two identifiers.

As explained above, PSK pings of different codes do not create significant
interference to each other, so if the two tags emit PSK pings, a base
station can indeed detect two symbols simultaneously every interval.
FSK pings usually mask each other, but if the two tags are about equally
strong, the base station can sometimes detect both, or it might detect
one in some intervals and the other in the rest. Either way, the base
station cannot partition the symbols into sequences, and the cyclic
repetitions do not help. 

To address this issue, we design a more sophisticated encoding that
can handle this challenge; it also offers improved error correction
and detection capabilities.

\subsubsection{\label{subsec:formal-model}A Formal Model for Symbolic Tag Identification}

We now present a formal model for tag identification using symbolic
pings.

We wish to encode $d$-bit identifiers using using an alphabet of
$\ell$ symbols. Tag $g$ emits a string $c(g)$ of symbols, one every
approximately $t_{g}$ seconds, repeatedly. 

The set of nominal inter-ping intervals $t_{g}$ is small, with values
in an approximate exponential progression, and is not given but can
be designed as part of the solution.\footnote{In ATLAS, users use inter-ping intervals of 1, 2, 4, 6, and 8 seconds,
but these particular values are not critical. Other values, such as
$1=1.75^{0}$, $1.75^{2}\approx3$, $1.75^{3}=5.4$ and $1.75^{4}=9.4$
are probably equally good from the users' perspective.} 

The size $\ell$ of the alphabet is also not given, but is affects
tradeoffs that we describe below, so it cannot be considered a free
variable.

We assume that a set of tags emits symbols. Their nominal inter-ping
intervals are arbitrary but belong to a small exponential-progression
set. The first ping of tag $g$ is a symbol at a random index in $c(g)$,
and it is emitted at a random uniform time between $0$ and $t_{g}$.

A receiver observes symbols from these strings, with erasures and
errors, but no timing errors. That is, if tag $g$ emits the symbol
\circleb{9} at time $t$, the receiver may detect \circleb{9} at
time $t$, or it may sometimes misclassify the symbol and detect \circleb{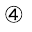}
at time $t$, or it may detect nothing at time $t$. But the receiver
does not detect anything at a time $t'$ in which no tag emitted a
symbol. Also, the tag detects at most one symbol per emission. (It
also makes sense to allow some spurious detections; what we want to
emphasize here is that detections are not subject to significant timing
errors). 

We do not characterize the distributions of erasures and errors (and
of spurious detections if the model included them), but we do make
some informal assumptions that guide our design. Most of them are
grounded in ATLAS design decisions explained earlier, and some are
grounded in preliminary data analysis of ATLAS systems. Our assumptions
regarding these distributions are as follows:
\begin{enumerate}
\item Misclassification errors are extremely rare. This is due to the fact
that symbols are encoded by long pseudo-random bit strings, and by
the fact that symbols are detected using cross correlation.
\item Erasures do occur and are strongly auto-correlated, for each tag.
That is, if the last few pings of a tag have not been erased, the
next ping is unlikely to be erased (the tag is probably close to the
base station or enjoys some other favorable RF propagation). If the
last few pings have been erased, the next ping is likely to be erased
as well (e.g., the tag is outside the radio range of the base station).
\item The actual inter-ping intervals of tag $g$ have expectation $E(g)\in[t_{g}(1-\delta),t_{g}(1+\delta)]$
for some small $\delta$ (e.g., $\delta\approx10^{-4})$ and are bounded
by $t_{g}(1-\epsilon)$ and $t_{g}(1+\epsilon)$ for some $\epsilon>\delta$.
The actual expectation is arbitrary (but not adversarial). 
\end{enumerate}
The goal of the receiver is to correctly associate as many detected
symbols with the identifier of the tag that emitted the symbol, with
constraints on several metrics:
\begin{enumerate}
\item The delay between the first detected symbol of a tag (or the first
after a long sequence of erasures) and the association of the symbol
with the tag, if the association is discovered. We allow such delays,
but we wish them to be bounded, especially when there are few or no
erasures.
\item The computational effort to perform the association. Since we allow
association delays, we measure computational effort in an amortized
sense. There can be easy and hard cases, but a solution that requires
solving hard computational problems frequently is not a good one.
\item The amount of memory that the association algorithm requires.
\item If we allow the receiver to associate a symbol more than once (with
later associations correcting supposed mis-associations), we also
wish to minimize the correction delay.
\end{enumerate}

\paragraph*{Effects of the Size of the Symbol Set}

A large symbol set (large $\ell$) allows encoding identifiers with
fewer symbols, so in general it tends to reduce the association delay.
The current implementation of ATLAS is an extreme case: it uses ideographic
symbols, so $\ell=2^{d}$, and association occurs at the first detection
of a ping from a tag.

However, a large symbol set for a symbolic encoding requires searching
(cross-correlating) for all the symbols, which may cause the receiver
to not process all the RF samples in searching mode. While the effects
of searching coverage less than 100\% with symbolic encoding can be
complex (because they depend on tracking-mode behavior for tags not
yet identified; see below for more details), we can make some simplified
general statements.

First, setting $\ell$ low enough such that typical base stations
can achieve 100\% searching coverage while searching for all symbols
simplifies the association and tracking-mode algorithms and improve
the performance of the association. 

Second, at searching coverage less than 100\%, performance degrades
as searching coverage degrades.

A small symbol set increases the probability that two tags emit the
same symbol at about the same time, too close to decide which detection
to associate with which tag. This can happen even if we already know
the identity of the two tags. In general, this may lead to failure
to localize at least one of the pings, and often both~\citep{ATLAS-Robust-Location-Estimation}.
ATLAS applications can easily tolerate such events if they are rare,
but not if they are common.

\paragraph*{Analysis of the Simple Encoding}

Let us analyze the simple encoding presented in Section~\ref{subsec:simple-encoding}
in this model.

If the number of tags with each nominal interval $t_{g}$ is small
relative to $t_{g}/\epsilon$ the probability of simultaneous pinging
(Figure~\ref{fig:start-1s-1s-simultaneous}) is small, so in most
cases the receiver can associate all the symbols of all the tags that
emitted each symbol in $c(g)$ at least once (if there are no misclassifications)
or at least three times or so (if there are rare misclassifications). 

Clearly, to maximize the number of correct associations, the receiver
should delay the associations as much as possible, in order to see
as many repetitions of each string before associating it with a tag
identifier. But this clashes with our first constraint, the secondary
goal of associating quickly, and also with the secondary goal of limiting
memory usage.

On the other hand, receiver that associates as soon as it detects
all the digits in a string has minimal delays, but it may mis-associate
symbols if there are symbol mis-classifications. An algorithm that
waits for two repetitions, or three or five if the first two are inconsistent,
will err less.

We can also minimize the delays by using a large alphabet, which allows
encoding the $d$ bits of tag identifiers with fewer symbols.

Now let us tackle a hard case, in which the number of tags with some
interval $t_{g}$ is large relative to $t_{g}/\epsilon$. As the number
of tags grows, the probability of simultaneous emissions grows. If
there is, say, exactly one pair of tags that emit simultaneously,
the receiver cannot correctly associate their symbols. But the receiver
can correctly associate symbols from other tags, so the overall fraction
of symbols that are not associated is still small (but may still be
harmful to the application). Also, since the expected intervals of
the two tags is different, their pings will drift away in time, allowing
them to be identified. The same drift may make other pairs simultaneous,
but once a sequence is identified, we can correctly associate its
symbols, except when the same symbol is emitted simultaneously by
another tag (this favors larger $\ell$).

\subsection{\label{sec:disambiguation-and-prime-periods}Separable Prime Periods
and a Cartesian Fountain Code}

This section describes a more sophisticated encoding that addresses
the challenges of our model much better. 

\subsubsection{\label{subsec:disambiguation}Coding for Disambiguation, Erasures,
and Error Detection}

We now describe a family of codes that encode tag identifiers and
that are robust to erasures (missing symbols), enable error detection
(to minimize mis-associations), and are robust to cases where two
tags emit symbols at about the same time. These codes do not address
the challenge of decoding identifiers of tags that transmit at different
inter-ping intervals; we address this challenge separately. Therefore,
in this section we assume that $t_{g}$ is fixed. 

We assume that base stations detect symbols and split them into sequences
of symbols detected at intervals in $[t_{g}(1-\epsilon),t_{g}(1+\epsilon)]$.
However, because tags can transmit simultaneously, each element of
such a sequence is a multiset of symbols (a multiset is a set that
can contain the same element, here a symbol, more than once).

For example, the first 10 detections in Figure~\ref{fig:start-1s-1s}
would generate the following two sequences, both of which contain
only singletons:
\[
\begin{array}{lllll}
\left\{ \circleb{0}\right\}  & \left\{ \circleb{0}\right\}  & \left\{ \circleb{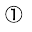}\right\}  & \left\{ \circleb{0}\right\}  & \left\{ \circleb{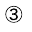}\right\} \\
\left\{ \circleb{7}\right\}  & \left\{ \circleb{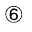}\right\}  & \left\{ \circlew{1}\right\}  & \left\{ \circleb{1}\right\}  & \left\{ \circleb{3}\right\} 
\end{array}
\]
The detections in Figure~\ref{fig:start-1s-1s-simultaneous}, however,
generate a single senquence of unordered multisets:
\[
\begin{array}{lllll}
\left\{ \circleb{0},\circleb{7}\right\}  & \left\{ \circleb{0},\circleb{6}\right\}  & \left\{ \circleb{1},\circlew{1}\right\}  & \left\{ \circleb{0},\circleb{1}\right\}  & \left\{ \circleb{3},\circleb{3}\right\} \end{array}
\]

We assume that sequences contains multisets that represent cyclic
repetitions of strings $c(g_{1})$, $c(g_{2})$, $c(g_{3})$, and
so on, with erasures and errors (wrong symbols). The \emph{index}
of a string $c(g_{j})$ in a sequence is the zero-based position of
the symbol of $c(g_{j})$ in the first multiset of the sequence, even
if that symbol is wrong or erased. For example, the index of $\circlew{1}\circleb{9}\circleb{7}\circleb{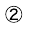}\circleb{0}\circleb{0}\circleb{1}\circleb{0}\circleb{3}\circleb{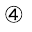}$
in the sequence above is 4 (the first $\circleb{0}$ at position 4
in the string appears in the first multiset, $\{\circleb{0},\circleb{7}\}$)
and the index of $\circlew{1}\circleb{1}\circleb{3}\circleb{4}\circleb{0}\circleb{0}\circleb{5}\circleb{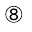}\circleb{7}\circleb{6}$
is 8.

We seek a code that can perform \emph{disambiguation} and \emph{error
detection} in such sequences and is robust to \emph{erasures}. We
characterize the performance of the code in two typical cases and
we ignore poor performance in other, unlikely cases. More specifically,
\begin{itemize}
\item The code should perform well when the sequence contains symbols from
exactly one string, in the sense that it should be able to correctly
decode the symbol from as few error-free non-erased symbols as possible
and that each additional non-erased symbol improves the ability of
the code to detect errors. We denote the number of non-erased symbols
required for decoding by $k$. Ideally, $k$ should be as close as
possible to $\log_{\ell}(2^{d})$, and the probability of not detecting
an error should shrink by about a factor of $1/\ell$ with each additional
symbol.
\item The code should perform well when the sequence contains error-free
symbols from two strings, in the sense that it should be able to identify
the two strings from as few size-two elements as possible, and that
each additional non-erased symbol (whether in a size-two multiset
or a singleton) improves the ability to detect errors.
\end{itemize}
Note that a code that performs well on these two cases can also handle
slight extensions. For example, if a sequence contains mostly singletons
but also one size-two element, we can assume all the singletons come
from a single string and treat the size-two element, which might contain
a spurious symbol from some other tag, as an erasure. If the assumption
is correct, we would be able to decode the string. If not, we would
still be able to detect the error in most cases. Similarly, if a sequence
contains mostly size-two elements but one element that is larger or
smaller, we can treat them as erasures.

Note that in more complicated cases, such as a sequence of singletons
that contain some elements from one strings and some from another,
we require nothing of the code. 

\paragraph*{Cartesian Codes}

The code that we propose is \emph{Cartesian}, in the sense that each
symbol encodes two entities from two separate strings. One of the
strings in our case is binary, and we represent its elements by $+$
and $-$. We will encode it using the least-significant bit of each
symbol where bit value $1$ corresponds to $+$ and bit value $0$
corresponds to $-$. The other string contains elements of a field.
We present the ideas using $\text{GF}_{16}$, so the elements are
hexadecimal digits. 

We use the binary code to perform disambiguation and index determination.
That is, to determine the index of each string in a sequence of size-two
multisets, and also to associate some of the symbols with the two
strings. 

We then use the field-elements that we associated from each string,
along with the index of that string, to decode the actual string,
using a separate error-correction and detection code.

For example, given the sequence of multisets that corresponds to Figure~\ref{fig:start-1s-1s-simultaneous},
the disambiguation and index-determination algorithm should produce
the following output:
\[
\begin{array}{llllcc}
\text{index 4:} & \circleb{0} & ? & ? & \circleb{0} & ?\\
\text{index 8:} & \circleb{7} & ? & ? & \circleb{1} & ?
\end{array}
\]

\subsubsection{Disambiguation and Index Determination}

Suppose that the binary disambiguation and index-determination code
is pseudo-random (we will work out the specific properties that it
needs to have later). We perform disambiguation and index determination
using the following algorithm. Each size-two multiset gives us two
signs. About half of the sign multisets will have two different signs
and about half will have the same sign, at random. We erase the multisets
with two signs, and we search for occurrences of the joint non-erased
subsequence in our code, where we consider the code to be cyclic.
For example, the least-significant bits of the multiset above (assuming
the least-significant bit of \circlew{1} is +) are
\[
\begin{array}{lllll}
\left\{ -,+\right\}  & \left\{ -,-\right\}  & \left\{ +,+\right\}  & \left\{ -,+\right\}  & \left\{ +,+\right\} \end{array}
\]
We now represent this sequence of multisets of signs by a sequence
of signs and erasures, where erasures are marked by $0$s. If all
the signs in a multiset agree, we replace the multiset by that sign;
otherwise, by an erasure. We obtain
\[
\begin{array}{lllll}
0 & - & + & 0 & +\end{array}\;.
\]
We now search for this subsequence in our code, repeated cyclically.
For example, suppose that our code is (subscripts indicate positions
within the code)
\[
\begin{array}{lccllllllc}
+_{0} & +_{1} & +_{2} & -_{3} & -_{4} & -_{5} & +_{6} & -_{7} & +_{8} & -_{9}\end{array}\;.
\]
We search for matches between the joint sign sequence (with erasures)
in two cyclic repetitions. In this case, we find two matches:
\[
\begin{array}{llllllllllllllcc}
+_{0} & +_{1} & +_{2} & -_{3} & -_{4} & -_{5} & +_{6} & -_{7} & +_{8} & -_{9} & +_{0} & +_{1} & +_{2} & -_{3} & -_{4} & \cdots\\
 &  &  &  & 0 & - & + & 0 & +\\
 &  &  &  &  &  &  &  & 0 & - & + & 0 & +
\end{array}
\]
As expected (since we know the solution), they are at indexes 4 and
8. If the search returns exactly two indexes, we know that these are
the indexes of our two strings. If the search returns more than two,
we must make the non-erased subsequence longer, until the search only
returns two indexes. A good code is one in which the probability of
finding more than 2 indexes for any subsequence with erasures drops
quickly with the length of the subsequence.

Once we determine the two indexes, we can disambiguate the symbols
in multisets in which the least-significant bits disagree. We align
the sequence with the repeated code and fill in erased signs (printed
in red for clarity):
\[
\begin{array}{llllllllllllllcc}
+_{0} & +_{1} & +_{2} & -_{3} & -_{4} & -_{5} & +_{6} & -_{7} & +_{8} & -_{9} & +_{0} & +_{1} & +_{2} & -_{3} & -_{4} & \cdots\\
 &  &  &  & \mathbin{\color{red}-} & - & + & \mathbin{\color{red}-} & +\\
 &  &  &  &  &  &  &  & \mathbin{\color{red}+} & - & + & \mathbin{\color{red}+} & +
\end{array}
\]
The filled (red) signs allow us to disambiguate a subset of the multisets:
\[
\begin{array}{llllcc}
\text{index 4:} & \circleb{0} & ? & ? & \circleb{0} & ?\\
\text{index 8:} & \circleb{7} & ? & ? & \circleb{1} & ?
\end{array}
\]
Now we attempt to use a separate error correction and detection code
operating on the high-order bits of each symbol, to decode the two
tag identifiers.

Clearly, this scheme breaks down if the two tags emit symbols with
the same index. All the least-significant bits will match, we normally
find one index in the code that corresponds to this substring. Because
there are no disagreement, there are no symbols that we can disambiguate.
We can either declare failure in this case, or we can try an exponential
number of partitioning the multisets into singletons; the error detection
code, described next, determines which partitions are consistent.
This works, as we discuss below, but it is expensive. Either way,
we want this event, in which the two tags transmit at the same index,
to be rare. 

\subsubsection{Choosing a Disambiguation Code}

We use a so-called maximal-length sequence, or m-sequence~\citep{doi:10.1109/PROC.1976.10411,doi:10.1007/978-1-4419-9595-7},
as a disambiguation code. In an cyclic binary m-sequence of length
$2^{k}-1$, every length-$k$ binary string appears exactly once as
a subsequence, so it is possible to determine the phase of a single
transmitter from any $k$ consecutive bits, and also from most non-consecutive
subsets of $k$ bits. Additional bits provide strong error detection
for the phase.

Also, the autocorrelation of an m-sequence is nearly perfect (absolute
value of 1 for any non-identity cyclic shift) and the number of $+1$s
and $-1$s differs by exactly 1.

Because the number of $+1$s and $-1$s is almost the same, the probability
that two transmitters at different phases emit the same bit is close
to $0.5$.

\subsubsection{Error Correction and Detection}

Since the disambiguation favors long binary codes, we also need a
long error correction and detection code. More specifically, we want
a code that can encode any $d$-bit identifier using an alphabet of
size $\ell/2$ (since we devote one bit of each symbol to the disambiguation
code) such that we can usually decode an identifier from a subset
of $\lceil\log_{\ell/2}(2^{d})\rceil$ symbols, and such that additional
non-erased symbols produce robust error detection.

Fountain codes provide such codes~\citep{doi:10.1049/ip-com:20050237}.
Let $n=\lceil\log_{\ell/2}(2^{d})\rceil$, let $m\geq n$ be the length
of the code (to be determined later), and let $\ell/2$ be a power
of a prime. The last condition ensures that $\text{GF}(\ell/2)$ is
a field. A fountain code of length $m$ for $\ell/2$ digit numbers
$x$ in $\text{GF}(\ell/2)$ is the matrix-vector product $y=Ax$
where $A$ is a random matrix in $\text{GF}(\ell/2)^{m\times n}$.

Since the matrix $A$ is random, most subsets of exactly $n$ rows
of it (corresponding to non-erased symbols in a received sequence
of singletons) are invertible, allowing decoding from most subsets
of size $n$ of the coded identifier. Row subsets with more than $n$
rows are overdetermined and provide strong error detection capabilities.

\subsubsection{Choosing the Length of the Code}

We now enumerate the aspects of the system that the length $m$ of
the code impacts. Understanding these factors helps us choose a good
length.

Tags store the code in their nonvolatile memories, so lengths of up
to about 10,000 symbols are feasible.

Let us now consider the impact of $m$ on the computational effort
at base stations. We assume that base stations perform the disambiguation
and decoding on subsequences of $O(n)$ symbols, which already provide
excellent error detection properties. The cost of naively searching
for matching indexes using doubly-nested loops is, therefore, $O(mn)$.
If we use the Fast Fourier Transform (FFT) to perform these cyclic
cross correlation computations, the cost is reduced to $O(m\log m)$.
The cost of solving a linear system of equations corresponding to
an arbitrary subset of $n$ columns of $A$ is $O(n^{3})$, and the
cost of performing error detection on overdetermined row subsets is
$O(n^{2})$. In principle, the cost of decoding can be reduced from
cubic to quadratic if we preprocess $A$ and store all the inverses
of row subsets of exactly $n$ rows, but this has a steep preprocessing
and storage costs, 
\[
O\left({m \choose n}n^{3}\right)\quad\text{and}\quad O\left({m \choose n}n^{2}\right)\;,
\]
which are impractical for relevant values of $m$ and $n$. We conclude
that the computational effort at receivers scales as $O(m\log m)$,
which is very moderate.

\begin{figure}
\begin{centering}
\includegraphics[width=0.47\textwidth]{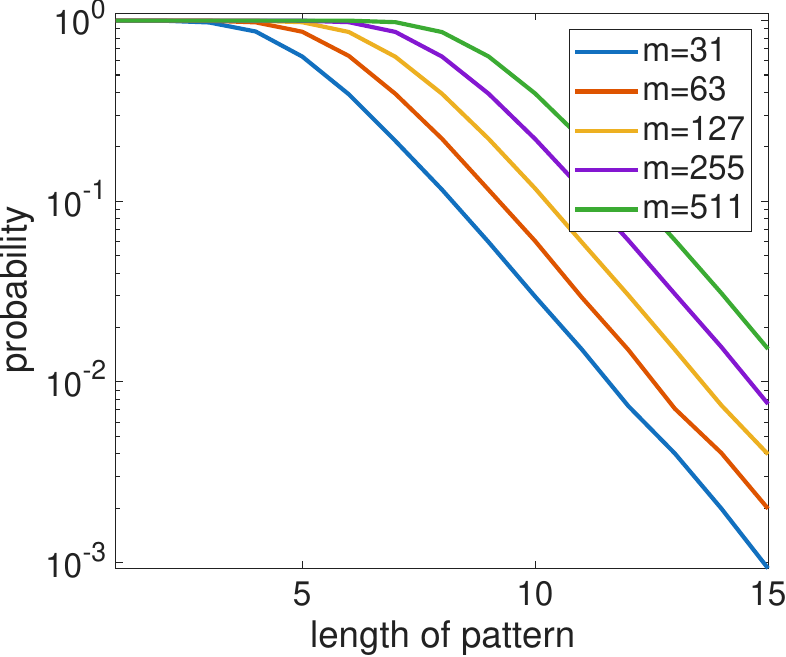}\hfill{}\includegraphics[width=0.47\textwidth]{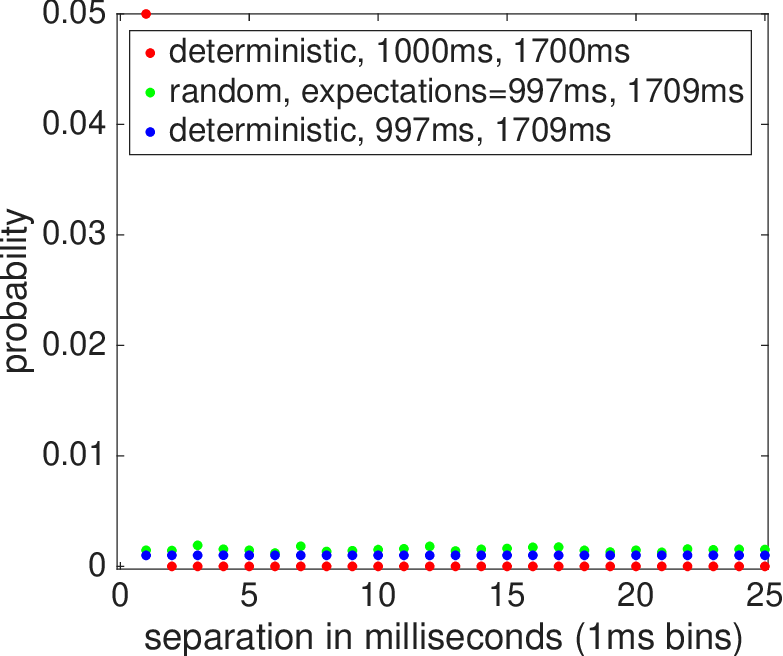}
\par\end{centering}
\caption{\label{fig:subseq-prob}Left: The probability that a short random
binary pattern appears in a long random binary vector. The displayed
probabilities were estimated from 100,000 random trials. Right: that
probabilities that two tags with different inter-ping intervals transmit
within $t$ milliseconds of each other for $t$ between $0$ and $25$.
The graph shows the probabilities for tags that transmit at intervals
of exactly 1000~ms and 1700~ms, exactly 997~ms and 1709~ms, and
at random exponentially-distributed intervals with expectations 997~ms
and 1709~ms.}
\end{figure}
Finally, we need to consider the impact of $m$ on index-determination.
When the sequence of multisets consists of singletons, the only concern
is that the non-erased subsequence should appear exactly once in the
binary code (otherwise we cannot determine the index). Assuming there
are no errors, the sequence appears once in the index at which it
was emitted. The probability that it appears elsewhere in a random
binary vector grows slowly with $m$. Similarly, when the sequence
of multisets consist of two-symbol multisets, the concern is that
the non-erased subsequence that we search for appears more than twice.
Figure~\ref{fig:subseq-prob} (left) explores this issue using a
simulation. Let us assume for the discussion that $n=10$. We see
that for $m=511$ the probability that a minimally-decodable subsequence
of length $10$ also appears at random in the code is almost 40\%,
and even a subsequence of length $15$ appears at random with a probability
of almost 2\%. On the other hand, for a shorter $m=31$ the corresponding
probabilities are 3\% and 0.1\%. 

On the other hand, for a relatively short $m=31$, the probability
that two tags that transmit simultaneously have the same index is
about 3\%, but for $m=511$ the probability drops to about 0.2\%.
However, the probability of simultaneous transmissions is not particularly
high (but this does happen).

The cost of decoding the identifiers of two tags that transmit simultaneously
at the same index is exponential in $n$, so it makes sense to minimize
the occurrence of such events by choosing a high $m$. On the other
hand, the cost of finding two candidate indexes for a subsequence
of singletons, or finding three for a subsequence of two-symbol multisets,
is that the subsequence must be extended before we can determine the
correct indices; this is tolerable, certainly at probabilities around
1\% or so.

We eventually decided to use $m=127$ and $\ell=32$.

\subsubsection{\label{subsec:prime-intervals}Separable Prime Inter-Ping Intervals}

Given that the disambiguation task favors long codes (a high $m$),
using a single start symbol to describe the inter-ping interval would
lead to long association delays. We could transmit the interval-marking
symbol more often; this would shorten the delay but would still impact
it. However, there is a better solution.

Since the exact intervals have no importance, we could choose a set
of periods that are relatively prime. For example, instead of using
intervals of 1000, 2000, 4000, and 8000~ms (1, 2, 4, or 8s; we use
milliseconds here because ATLAS uses coarse timestamps with 1~ms
resolution), we could choose intervals of 1009, 2003, 4001, and 8009~ms.
To users of ATLAS, these are just as good. If tags transmitted at
these intervals exactly ($\epsilon=0$), the ping times at one interval
would be essentially random with respect to ping times at another
interval. 

However, tags do not transmit exactly on schedule. For example, a
tag with nominal $t_{g}=2003$ but with an actual interval of $2002.25$,
an error of 374~ppm (0.0374\%). Every ping is spaced exactly 8009~ms
from one transmitted three intervals ago, making it difficult or impossible
for a base station to determine the interval. This interval error
is quite large, but a smaller error could still generate a schedule
that coincides with that of a tag with a nominal 8009~ms interval
that transmits a bit too often. 

Therefore, we propose to use primes that are spaced away from multiple
of each other. For example, for $\epsilon=0.005$:
\begin{itemize}
\item $997$
\item $2011>2\times997(1+\epsilon)=2003.97$
\item $4049>2\times2011(1+\epsilon)=4042.11$
\end{itemize}
and so on. For $t_{g}$ values in an exponential progression with
base $1.7$, which is closer to current ATLAS intervals, the intervals
might be:
\begin{itemize}
\item $997$
\item $1709>1.7\times997(1+\epsilon)\approx1703.4$
\item $2999>1.7\times1709(1+\epsilon)\approx2919.8$
\item $5147>1.7\times2999(1+\epsilon)\approx5123.8$
\item $8803>1.7\times5147(1+\epsilon)\approx8793.6$
\end{itemize}
The effective exponential factor is greater than 1.7 due to the separation
by an additional $1+\epsilon$ factor and due to the distance between
primes.

Figure~\ref{fig:subseq-prob} (right) shows the utility of this approach.
Tags that start at the same time and ping every $1000$ and $1700$~ms
transmit simultaneously 5\% of the time, because the intervals have
a large common denominator, $100$. Tags that start at the same time
and ping every $997$ and $1709$~ms transmit simultaneously only
about 0.1\% of the time. Inter-ping intervals of about 2~ms, 3~ms,
and so on between the two tags also occur at a probably of about 0.1\%
each. This is lower than the corresponding probabilities for tags
whose inter-ping intervals are random with an exponential distribution
of $997$ and $1709$~ms.

\subsection{\label{sec:Implementation}Implementation}

We now describe the data structures that ATLAS uses to identify tags
from symbolic detections. The description is high-level, as most of
the low-level details of ATLAS are irrelevant to this article. More
detailed implementation notes are publicly available in the second
author's MSc thesis~\citep{YuvalBirmanMSC}.

\subsubsection{Overview}

We implemented support for symbol tags in ATLAS base stations. In
principle identifying tags in the server can help identify tags that
are not received consistently by any one base station, but we considered
the need weak and the implementation too complicated, at least initially.
For additional discussion of this issue, see Section~\ref{subsec:Identifying-Tags-at-the-Server}
below.

Our implementation relies on a property of ATLAS base stations: they
process RF samples in both tracking mode and searching mode in monotonic
time order. Therefore, if we perform a tracking task at time $t$,
we know that all future tracking tasks will handle times larger or
equal to $t$, and similarly for searching tasks. There is no time
ordering between searching and tracking.

ATLAS base stations that support symbol tags search for all the symbol
transmissions, represented in base stations by \texttt{AtlasSymbolTracker}
objects. All of these objects are always part of the base station's
search set. This implies that searching mode will detect transmissions
of both yet-unidentified tags and of identified tags. We need to process
the two types differently.

Once a tag is identified, the base station creates an \texttt{AtlasCyclicTracker}
object to represent the tag and inserts it into the tracking set.
This tracker anticipates the time and symbol of future transmissions
of the tag so the base station can process them efficiently in tracking
mode.

When a symbol transmission is detected in searching mode, it is usually
put aside until the base station is certain that it does not correspond
to a transmission by an already-identified tag. The base station can
determine that this is the case if (1) there are no identified tags
at all, or (2) tracking mode is already processing RF samples at times
later than this detection's arrival time.

Once a detection of a symbol in searching mode is old enough to guarantee
that it does not correspond to any identified tag, it is reported
to a specialized data structure, called the \emph{tag labeler}, whose
role is to identify symbol tags. We explain below how it does this.

Once the labeler identifies a tag, it marks its detections (stored
in the labeler) with the tag's identifier and sends these detections
to the server. It also creates an \texttt{AtlasCyclicTracker} for
the tag and adds this tracker to the base station's tracking set. 

\subsubsection{How The Detection Labeler Works}

The labeler maintains a set of sequences of sets of nearly-simultaneous
detections separated in time approximately by admissible inter-ping
intervals.

Each sequence stores a list of sets of \texttt{Detection} objects,
which are also used to represent detection of ideographic codes. The
length of the list equals the length of the code, namely 127. 

A sequence is created whenever a detection (from an unidentified tag)
cannot be associated with an existing sequence. The new sequence stores
the detection that caused it to be created. The period of the sequence
is not yet known. 

When the labeler receives a new detection, it attempts to associate
it with one of the existing sequences, checking them one by one until
one matches, or until all of them have been checked. 

The detection matches a sequence with a yet-unknown period if and
only if the time difference between it and the detection that created
the sequence is approximately a multiple of an admissible inter-ping
interval. When such a match occurs, the sequence is marked with the
nominal inter-ping interval.

A detection matches a sequence with a known (marked) interval if the
time difference between it and the last detection in the sequence
is approximately a multiple of the inter-ping interval of the sequence.
Note that using only the last detection in the sequence allows the
labeler to cope with inexact inter-ping intervals.

Whenever a detection is added to a sequence, the labeler checks if
the number of non-empty sets in the slots exceeds a threshold that
allows identification of tags (in our current parameters, at least
10, which does not incorporate error detection, but the threshold
can be easily modified). If so, the labeler attempts to identify the
tag or tags represented by the sequence and their phases, using the
algorithm described in Section~\ref{subsec:disambiguation}. 

The identification returns a set of (tag identity, phase) pairs. For
each identified tag, the labeler reconstructs the tag's full 127-symbol
code and computes its support: the number of detections stored in
the sequence whose symbol agrees with that code, at the detection's
slot and under the identified phase. The support serves both as a
sanity check and, when a detection is consistent with more than one
identified tag, as a tie-breaker.

The labeler then assigns each detection in the sequence to the identified
tag whose code explains it, that is, the tag whose code, shifted by
its phase, carries the detection's symbol in the detection's slot.
A detection that is consistent with more than one identified tag is
left unassigned for the moment. When a detection is assigned, its
tag-identifier field is filled and the detection is sent to the server,
as described at the beginning of the section.

Identifying a detection also deletes it from the labeler's sequences.
A single detection can belong to several sequences at once, because
it may fit the timing grid of more than one candidate period. Once
a detection has been marked and sent, it is therefore removed from
every sequence in the sequence bank. This ensures that a detection
is never labeled or sent twice, and it cleans up other sequences (removes
unrelated detections, thereby hopefully allowing the other detections
in the sequence to be identified).

Deleting identified detections does not necessarily empty the sequence
that produced them. A sequence may retain a residual: detections that
fall on its timing grid but that none of the identified codes explains.
This typically happens when a second tag is entangled on the same
grid and was not resolved by the first identification; such a tag
rarely opens a sequence of its own, since its detections keep matching
the existing sequence. The labeler therefore keeps the sequence alive
and, once the residual has again grown past the identification threshold,
re-runs the identification on it, discovering and labeling the second
tag. To guard against a mixed residual producing a spurious identity,
a residual identification is accepted only if the newly identified
tag's support is itself at least the identification threshold.

Finally, when the labeler shuts down, any detections that are still
unassigned, whether ambiguous or belonging to sequences that were
never identified, are sent to the server marked as unknown rather
than being discarded, so that no detection is lost from the record.

\subsubsection{Encoding the Least-Significant Bit of Symbols with an FSK Sign}

Our implementation uses 16 pseudo-random binary sequences and their
16 inversions to represent 32 symbols. The inversion represents the
least-significant bit of the symbol, which is used to represent the
disambiguation and index-determination sequence. As described in Section~\ref{subsec:ATLAS-Pings}
the use of inversions halves the computational effort required to
detect symbols.

\subsubsection{\label{sec:Tag-Programming-and-Scheduling}Tag Programming and Scheduling}

The firmware of ATLAS tags was extended to support self identification
and so was the mechanism that is used to define the behavior of tags
and to program them. The firmware is open source and available at
\texttt{https://github.com/sivantoledo/vildehaye-firmware}.

Tags store the bit strings for all symbols in flash. The strings are
stored, packed into bytes, in \texttt{coded-symbols.c}. The strings
were generated using the ATLAS command \texttt{atlas-code}, one at
a time, and pasted into this file.

Tags transmit a cyclic sequence of symbolic code if the (new) static
variable \texttt{codes\_sequence} (in \texttt{tag.c}) is not null,
but rather stores a pointer to an array of bytes that each represents
one symbol in the sequence. This variable is set by the function \texttt{atlas\_setSymbolSequence}
in the same file, which is called at startup time if the block of
parameters in flash that defines the behavior of the tag contains
a command to set it. The argument of the command is the sequence. 

If this variable is set, the function \texttt{atlasGetSlotAction}
(also in \texttt{tag.c}) fills an array in RAM with the bit string
for the next symbol to transmit. Otherwise, the function chooses an
array in RAM to transmit from (usually one out of two); the values
in these arrays are filled at startup time with the ideographic code(s)
that the tag transmits. The function \texttt{atlasGetSlotAction} itself
is called from scheduleAdvance, which is called at the end of each
activity interval of the tag. This ensures that the copying of the
bit string from flash to RAM occurs after each transmission, not just
before it, so it has no influence on the timing of pings.

We have experimented to determine whether the CC1310/CC1350 (the RF
microcontroller that powers most tags) can transmit the bit strings
directly from flash, but all of these experiments failed, even when
we instructed the memory controller to disable the cache. Either the
radio core cannot read from these addresses in flash, or flash is
too slow (much less likely, even at the relatively high bitrate of
around 1~Mb/s that ATLAS uses). The copying consumes some energy,
but seems inevitable.

The Java code that programs tags (ATLAS command \texttt{vh-program})
builds the block of parameters that it programs into tags from tag
definitions, usually referring to templates. For an example of definitions
of a tag that transmits an ideographic code and a tag that transmits
a symbol sequence, see~\citep{YuvalBirmanMSC}.

\section{\label{sec:Results}Results}

We now describe how we tested the new code and verified that it works
as it should. We focus on an end-to-end simulation; the code also
include unit tests for the disambiguation and error determination
algorithm and for the fountain code, but we do not discuss these fairly
trivial tests here.

The simulation is driven by the \texttt{Simulator} class. An inner
class called \texttt{Tag} represents a symbol tag. Each tag has an
identifier that is mapped to a sequence of symbols and a fixed inter-ping
period that is the sum of a nominal period and a small fixed drift.
The instantaneous state of a tag also includes its next transmission
time and the index of the next symbol it will transmit. 

The simulator currently initializes 4 tags, two with a nominal period
of 2.039~s, the same drift, and the same start time (so they transmit
simultaneously, to test the labeler in this case), one with a period
of 4.091~s, and one with a period of 6.13~s. The drifts range in
absolute value from 0.3 to 0.5~ms.

The interface between the base-station program, invoked by the ATLAS
\texttt{receiver} command, and the simulator is through a method called
\texttt{correlate} that normally performs cross-correlation computation
on a block of RF samples. When the program is invoked with an option
that tells it to use this simulator rather than a hardware receiver
(\texttt{radioHint=\hspace{0pt}simulator}) it calls a version of
the method implemented in the simulator rather than the normal \texttt{correlate}
method.

The \texttt{correlate} method of the simulator performs no cross-correlation
computations. Instead, it checks if any of the tags emits the code
that the correlation task specifies within the time span contained
in the buffer of (simulated) RF samples. If so, it returns a result
indicating a cross-correlation peak with a high SNR at the time of
the simulated transmission. Otherwise, it returns a result indicating
that there are no high-SNR peaks in the cross-correlation signal. 

The simulator generates transmissions on demand, as indicated by the
progression of time reflected in the time stamps of the blocks of
RF samples. Generated transmissions are stored in time-ordered queues,
one per code, because the \texttt{correlate} may search for the same
code at the same time twice, once in searching mode and once in tracking
mode.

The base station code calls \texttt{correlate} with a reference to
a block of RF samples that it received from an object representing
the receiver. In our simulation there is no hardware receiver, so
we use instead an object from a class designed to replay reception
from a \texttt{wav} file containing recorded RF samples. In simulation
runs, this class simply returns buffers of samples with arbitrary
values, not values from a \texttt{wav} file, since the values are
never used. This class returns buffers only if the represent times
in the recent past. If the requested buffer contains samples in the
future, the code waits. If the requested samples are too old (relative
to the cyclic buffer of RF samples that ATLAS base stations use with
hardware receivers), the request is refused with an error code indicating
that the requested samples are no longer available. This behavior
causes the simulator to run in real time; a simulation that should
last 5 minutes actually takes about 5 minutes, and each transmission
is detected only after its emission time has passed.

The \texttt{correlate} method returns at most one detected peak per
code per buffer, just like the ATLAS signal-processing code (see Section~\ref{sec:Signal-Processing-Modifications}
below for more details). This implies that not every generated transmission
is detected by the base-station program.

We have used this simulator to test and debug our implementation.
The testing is facilitated by detailed traces, log files, and a detailed
summary that the simulator generates. For an example of such a summary,
see~\citep{YuvalBirmanMSC}.

\subsection{\label{subsec:Testing-the-Limits}Testing the Limits of the Implementation}

We also used the simulator to test the limits of the implementation
of the algorithms, by varying the parameters of the simulation.

More specifically, we varied two parameters: the drift in the inter-ping
intervals and the probability that a transmission is received by the
base station with a sufficiently high SNR. 

The variation in the drift parameters is simple. The nominal drifts
in the simulation are 0.5~ms, 0.3~ms, and --0.4~ms. We varied
these values by multiplying all of them by 2, 3, or 6, leading to
maximal drifts of 0.5~ms (the base simulation), 1.0, 1.5, or 3.0~ms.
Our implementation of the labeler can cope with a drift of up to 2~ms.

The variation in reception probability is implemented by independent
random dropping of transmissions at loss probabilities of 0\% (the
base simulation), 30\%, or 50\%. Note that a transmission that is
not dropped may still not be detected, if the same symbol appears
more than once in a block of RF samples; see Section~\ref{sec:Signal-Processing-Modifications}
for more details.

\begin{table}
\begin{centering}
\begin{tabular}{lrr}
Drift Factor (Max Drift) & $\frac{\#\text{ Received Transmissions}}{\#\text{ Transmissions}}$  & $\frac{\#\text{ Identified Detections}}{\#\text{ Detections}}$\tabularnewline[4pt]
\hline 
\noalign{\vskip4pt}
$\times0$ (No drift at all) & 100\% & 100\%\tabularnewline
$\times1$ (0.5~ms) & 100\% & 100\%\tabularnewline
$\times2$ (1.0~ms) & 100\% & 100\%\tabularnewline
$\times3$ (1.5~ms) & 100\% & 100\%\tabularnewline
$\times6$ (3.0~ms) & 100\% & 18\%\tabularnewline
$\times0$ (No drift at all) & 50\% & 98\%\tabularnewline
$\times1$ (0.5~ms) & 70\% & 95\%\tabularnewline
$\times1$ (0.5~ms) & 50\% & 48\%\tabularnewline
$\times2$ (1.0~ms) & 50\% & 5\%\tabularnewline
\end{tabular}
\par\end{centering}
\caption{\label{tab:stress-testing}The results of testing the limits of the
implementation.}
\end{table}
The results, for runs of 10 minutes, are shown in Table~\ref{tab:stress-testing}.
We see that the code can easily cope with drift of up to 2~ms but
once drift is larger, the labeler no longer correctly associates detections
with sequences, leading to numerous unidentified detections. Random
failures to receive transmissions have almost no effect when the failure
probability is low. When we set the failure probability to 50\% few
or no detections were identified, but this is caused primarily by
the simulation being too short.

\subsection{\label{subsec:End-to-End-Testing}End-to-End Testing}

Finally, we also programmed one tag to emit its identifier using a
coded symbol sequence, tag 972002001026 whose definition is shown
in Section~\ref{sec:Tag-Programming-and-Scheduling}, and we ran
an ATLAS ad-hoc receiver instructed to search for symbol codes. The
receiver was able to detect and track the tag once it received a sufficient
number of codes.

\section{\label{sec:Discussion}Discussion}

In this section we describe two possible enhancements of the implementation.

\subsection{\label{sec:Signal-Processing-Modifications}Signal-Processing Modifications}

The ATLAS's signal processing library performs demodulation and cross-correlation
computations~\citep{ATLAS-DSP-GPU-CCPE,YanivRubinpurMSC}. It is
implemented in C and in a combination of C and CUDA. The cross-correlation
function computes the cross correlation between a block of samples
that are the output of the demodulation function (or a block of RF
samples, for phase-shift keying) and one or more blocks of samples
of pseudo-random codes that tags may emit. 

To make ATLAS as computationally efficient as possible, the Java code
does not request back the entire cross-correlation signal (although
it can), but rather a summary of the signal around the sample with
the maximal absolute value. The summary contains a small window of
samples, along with statistics of the rest of samples, used to estimate
the SNR of the peak. 

That is, for every block of RF samples and every pseudo-random code,
ATLAS base stations compute just the location in time and the SNR
of the maximal cross-correlation. If the same code appears twice in
the block of RF samples, ATLAS will only detect one instance.

The rationale behind this decision was that the same code cannot appear
more than once, since each tag emitted a unique code, and blocks of
RF samples are always much shorter than the inter-ping interval.

However, with symbol tags, different tags do emit the same code, so
a block of RF samples spanning about 120~ms (the length of blocks
of samples processed in searching mode) can certainly contain more
than one instance of a particular code.

The current implementation will simply miss all but one of the instances,
leading to erasures. Since ATLAS can handle erasures, this is not
a fatal flaw, but we can do better.

A more appropriate structure for the interface would allow the Java
to request summaries of the cross-correlation signal around all the
peaks whose absolute value exceed some threshold. The threshold would
need to be determined based on the desired SNR and on the level of
noise in the block. An alternative design is to set the threshold
in terms of SNR and to let the C/CUDA code estimate the SNR. 

We also note that the current noise estimator uses samples far from
the cross-correlation peak. This uses again the same assumption, that
the peak is unique. If we assume that there might be multiple peaks
corresponding to multiple instance of the code, the noise-level estimator
would need to either avoid the neighborhoods of all the peaks, or
to rely on cross-correlation with a code that is known not to appear
in the RF samples.

\subsection{\label{subsec:Identifying-Tags-at-the-Server}Identifying Tags at
the Server}

Our algorithms for identifying symbol tags can be implemented on both
base stations and the server. There are several distinct differences
in how the algorithms would behave and on the preconditions that they
require:
\begin{itemize}
\item On base stations, each transmission is detected at most once in searching
mode. If searching-mode detections were reported to the server (currently
they are not), the server might receive multiple detections of the
same transmission from an unidentified tag.
\item The set of detections of the same transmission on the server might
have slightly different time stamps, so the server would need to estimate
the clock offsets of the base stations to group the detections correctly.
This is already required for localization, so this is not a serious
issue.
\item If tag identification was performed on the server, it could detect
tags from a sequence of detections on two or more base stations, even
if each of the base stations did not detect the tag enough times to
identify it. 
\item On the other hand, if tag identification was performed only on the
server, base stations disconnected from the Internet would not identify
tags, would not process their transmission in tracking mode, and hence
might lose more detections due to computational overload than connected
base stations.
\item In principle tag identification can be carried out on both base stations
and the server, but this would require synchronizing the labeler data
structures in some way, adding more code and algorithms.
\end{itemize}

\section{\label{sec:Conclusions}Conclusions}

We have shown that it is possible to build a time-of-arrival tracking
system in which tags emit pings that are optimized for localization
performance, not for conveying information (like the tag number),
but still allow receivers to automatically identify which tag emitted
which transmission.

The ability to do so depends on two characteristics of the tracking
system, both of which are present in ATLAS. The first is that each
tag emits pings at one of several inter-ping intervals that are known
to receivers. This allows receivers to group received pings into sequences
emitted by different tags. The sequences can contain erasures, which
receivers can detect using ping arrival times.

The second characteristic of ATLAS that we rely on is that pings from
a given tag are typically detected by a base station for several minutes
or longer. Within such span of detected pings, base station often
detect almost all the pings (that is, within such spans, erasures
are rare). This allowed us to design a coding scheme that encodes
the tag identifier not within one ping (a packet with readable information),
but along a cyclic sequence of pings. 

The coding scheme that we designed for these cyclic sequences encodes
both the tag number, with a very strong error detection and correction
code, and it also encodes the phase of the code (in which ping the
sequence begins). This second code allows receivers to determine where
each detected ping or symbol is placed in the error-correcting code.
The same code also allows receivers to disambiguate most transmissions
from two tags that transmit almost simultaneously.

We have implemented the method in the ATLAS wildlife tracking system
and we have tested it using both a simulator and a real tag and a
real ATLAS receiver, which was able to identify the tag.

Deployment in ATLAS requires additional testing on a larger scale,
with multiple tags, ideally moving within the coverage area of the
system. We also noted in Section~\ref{sec:Signal-Processing-Modifications}
that the current signal-processing algorithms in ATLAS are not optimized
for codes that are transmitted by multiple tags and that this may
slow down tag identification in heavily loaded receivers that detect
transmissions from many tags. However, we believe that this limitation
is minor and should not preclude the new coding scheme from being
deployed.

\vspace{6pt}

\authorcontributions{Conceptualization, S.T.; methodology, S.T. and Y.B.; software, S.T.
and Y.B; validation, S.T. and Y.B.; formal analysis, S.T and Y.B.;
investigation, S.T and Y.B.; resources, S.T.; writing---original
draft preparation, S.T and Y.B; writing---review and editing, S.T
and Y.B; visualization, S.T and Y.B; supervision, S.T.; project administration,
S.T.; funding acquisition, S.T. All authors have read and agreed to
the published version of the manuscript. }

\funding{This research was funded in part by a grant from the Blavatnik Computer
Science Research Fund.}

\institutionalreview{Not applicable (the study did not involve humans or animals). }

\dataavailability{The original code that implements the algorithms described in this
article, as well as the code that was used to generate the graphs
in Figure~\ref{fig:subseq-prob} are openly available in Zenodo at
\url{https://doi.org/10.5281/zenodo.24720657}. }

\acknowledgments{During the research reported in this article, the authors used ChatGPT,
Claude, Gemini, and Perplexity AI chat agents to clarify technical
issues related to fountain codes and to sequence codes (e.g. m-sequences),
as well as to generate code to implement coding and decoding. We have
also used the same AI chat agents to suggest ideographic letters appropriate
for the illustrations in the article. The authors have reviewed and
edited the output and take full responsibility for the content of
this publication.}

\conflictsofinterest{The authors declare no conflicts of interest. The funder had no role
in the design of the study; in the collection, analyses, or interpretation
of data; in the writing of the manuscript; or in the decision to publish
the~results.}

\abbreviations{Abbreviations}{The following abbreviations are used in this manuscript:\\
\noindent%
\begin{tabular}{@{}ll}
BER & Bit error rate\tabularnewline
FSK & Frequency-shift keying\tabularnewline
PSK & Phase-shift keying\tabularnewline
RF & Radio frequency\tabularnewline
RNG & Random-number generator\tabularnewline
SNR & Signal-to-noise ratio\tabularnewline
\end{tabular}}

\begin{adjustwidth}{-\extralength}{0cm}{}

\reftitle{References}

\externalbibliography{yes}

\bibliography{atlas}

@Article{doi:10.3390/s21103534,
AUTHOR = {Aman, Waqas and Rahman, Muhammad Mahboob Ur and Abbas, Hasan T. and Khalid, Muhammad Arslan
          and Imran, Muhammad A. and Alomainy, Akram and Abbasi, Qammer H.},
TITLE = "Securing the Insecure: A First-Line-of-Defense for Body-Centric Nanoscale Communication Systems Operating in {THz} Band",
JOURNAL = {Sensors},
VOLUME = {21},
YEAR = {2021},
NUMBER = {10},
ARTICLE-NUMBER = {3534},
URL = {https://www.mdpi.com/1424-8220/21/10/3534},
DOI = {10.3390/s21103534}
}

@Article{doi:10.3390/s21134362,
AUTHOR = {Chen, Yue and Chen, Xiang and Lei, Yingke},
TITLE = {Emitter Identification of Digital Modulation Transmitter Based on Nonlinearity and Modulation Distortion of Power Amplifier},
JOURNAL = {Sensors},
VOLUME = {21},
YEAR = {2021},
NUMBER = {13},
ARTICLE-NUMBER = {4362},
URL = {https://www.mdpi.com/1424-8220/21/13/4362},
DOI = {10.3390/s21134362}
}

@Article{doi:10.3390/drones8080391,
AUTHOR = {Zheng, Yunfei and Zhang, Xuejun and Wang, Shenghan and Zhang, Weidong},
TITLE = {Convolutional Neural Network and Ensemble Learning-Based Unmanned Aerial Vehicles Radio Frequency Fingerprinting Identification},
JOURNAL = {Drones},
VOLUME = {8},
YEAR = {2024},
NUMBER = {8},
ARTICLE-NUMBER = {391},
URL = {https://www.mdpi.com/2504-446X/8/8/391},
DOI = {10.3390/drones8080391}
}

@Article{doi:10.3390/s25030648,
AUTHOR = {Tang, Chunyang and Lian, Jing and Zheng, Li and Gao, Rui},
TITLE = {Specific Emitter Identification Method for Limited Samples via Time–Wavelet Spectrum Consistency},
JOURNAL = {Sensors},
VOLUME = {25},
YEAR = {2025},
NUMBER = {3},
ARTICLE-NUMBER = {648},
URL = {https://www.mdpi.com/1424-8220/25/3/648},
DOI = {10.3390/s25030648}
}

@misc{ATLASUsersGuide,
  title="A Guide to {ATLAS}, {Vildehaye}, and {Kamadata}",
  author="Sivan Toledo",
  year=2026,
  howpublished="Available at \url{http://atlas.wildlifetracking.net}",
  }

@ARTICLE{doi:10.1109/PROC.1976.10411,
  author={MacWilliams, F.J. and Sloane, N.J.A.},
  journal={Proceedings of the IEEE}, 
  title={Pseudo-random sequences and arrays}, 
  year={1976},
  volume={64},
  number={12},
  pages={1715--1729},
    doi={10.1109/PROC.1976.10411}}

@BOOK{doi:10.1007/978-1-4419-9595-7,
    author="Don Torrieri",
    title="Principles of Spread-Spectrum Communication Systems",
    editition="2nd",
    year=2011,
    publisher="Springer",
    doi="10.1007/978-1-4419-9595-7",
}

@article{doi:10.1049/ip-com:20050237,
  author = {D.J.C. MacKay },
  title = {Fountain codes},
  journal = {IEE Proceedings - Communications},
  volume = {152},
  issue = {6},
  pages = {1062--1068},
  year = {2005},
  doi = {10.1049/ip-com:20050237},
}

@article{ATLAS-Robust-Location-Estimation,
title = "Robust Time-of-Arrival Location Estimation Algorithms for Wildlife Tracking",
author = "Eitam Arnon and Shlomo Cain and Assaf Uzan and Ran Nathan and Orr Spiegel and Sivan Toledo",
doi = "10.3390/s23239460",
volume = 23,
year=2023,
journal = "Sensors",
xissn = "1424-8220",
xpublisher = "MDPI",
}

@article{ATLAS-DSP-GPU-CCPE,
  author="Yaniv Rubinpur and Sivan Toledo",
  note="Journal version of HeteroPar 2020 paper",
  doi="10.1002/cpe.6506",
  title="Signal processing for a reverse-{GPS} wildlife tracking system: {CPU} and {GPU} implementation experiences",
  journal="Concurrency and Computation: Practice and Experience",
  volume = "34",
  number=14,
  year=2022,
}

@inproceedings{vh-ipsn,
  author="Sivan Toledo and
          Shai Mendel and
          Anat Levi and
          Yoni Vortman and
          Wiebke Ullmann and
          Lena-Rosa Scherer and
          Jan Pufelski and
          Frank van Maarseveen and
          Bas Denissen and
          Allert Bijleveld and
          Yotam Orchan and Yoav Bartan and
          Sivan Margalit and
          Idan Talmon and
          Ran Nathan",
  title="Vildehaye: A Family of Versatile, Widely-Applicable, and Field-Proven
         Lightweight Wildlife Tracking and Sensing Tags",
  booktitle="Proceedings of the ACM/IEEE International Conference on Information Processing in Sensor Networks (IPSN)",
  publisher="IEEE",
  year=2022,
  note="Also available on arXiv, \url{https://arxiv.org/abs/2206.06171}",
  xurl="Pubs/vh-ipsn.pdf",
  doi="10.1109/IPSN54338.2022.00008",
}

@article{WATLAS-system,
title = "{WATLAS}: high-throughput and real-time tracking of many small birds in the Dutch Wadden Sea",
author = "Bijleveld, {Allert I.} and {van Maarseveen}, Frank and Bas Denissen and Anne Dekinga and Emma Penning and Selin Ersoy and Gupte, {Pratik R.} and {de Monte}, Luc and {ten Horn}, Job and Bom, {Roeland A.} and Sivan Toledo and Ran Nathan and Beardsworth, {Christine E.}",
year = "2022",
doi = "10.1186/s40317-022-00307-w",
volume = "10",
journal = "Animal Biotelemetry",
xissn = "2050-3385",
xpublisher = "BioMed Central Ltd.",
number = "1",
}

@INPROCEEDINGS{modulation,
  author={Andrey Leshchenko and Sivan Toledo},
  title="Modulation and Signal-Processing Tradeoffs for Reverse-{GPS} Wildlife Localization Systems",
  pages={154--165},
  booktitle="Proceedings of the European Navigation Conference (ENC)",
  year={2018},
  xurl="Pubs/modulation-ieee-copyright.pdf",
  doi="10.1109/EURONAV.2018.8433240",
  xmonth=jun,
}

@inproceedings{atlas-accuracy,
  title="Characterizing the Accuracy of a Self-Synchronized Reverse-{GPS} Wildlife Localization System",
  author="Adi Weller and Yotam Orchan and Ran Nathan and Motti Charter Anthony J. Weiss and Sivan Toledo",
  booktitle="Proceeings of the 15th ACM/IEEE International Conference on Information Processing in Sensor Networks (IPSN)",
  xnote="Best-Paper Award",
  xpages="1--12",
  xurl="Pubs/accuracy-ipsn16-ieee-copyright.pdf",
  xmonth=apr,
  address="Vienna, Austria",
  year=2016,
  doi="10.1109/IPSN.2016.7460662",
}

@inproceedings{TagsEDERC2014,
  title="Lightweight Low-Cost Wildlife Tracking Tags using Integrated Tranceivers",
  author="Sivan Toledo and Oren Kishon and Yotam Orchan and Yoav Bartan and Nir Sapir and Yoni Vortman and Ran Nathan",
  booktitle="Proceeings of the 6th Annual European Embedded Design in Education and Research Conference (EDERC)",
  pages="287--291",
  address="Milano, Italy",
  xmonth=sep,
  year=2014,
  xurl="../tags/",
  doi="10.1109/EDERC.2014.6924406",
}

@mastersthesis{YuvalBirmanMSC,
  title="Self Identification of Time-of-Arrival Tracking Transmitters",
  author="Yuval Birman",
  school="Tel Aviv University",
  year=2026,
  localurl="https://www.tau.ac.il/~stoledo/Bib/Pubs/TalAvinaryMSc.pdf",
  url="https://tau.primo.exlibrisgroup.com/permalink/972TAU_INST/5i0q6a/alma9934114488704146",
}

@mastersthesis{TalAvinariMSC,
  title="Clock Modeling and Synchronization
         for Radio Time-of-Arrival Localization Systems",
  author="Tal Avinari",
  school="Tel Aviv University",
  year=2022,
  localurl="https://www.tau.ac.il/~stoledo/Bib/Pubs/TalAvinaryMSc.pdf",
  url="https://tau.primo.exlibrisgroup.com/permalink/972TAU_INST/5i0q6a/alma9933372807304146",  
}

@mastersthesis{YanivRubinpurMSC,
  title="High-Performance {GPU} and {CPU} Signal Processing for a Reverse-{GPS} Wildlife Tracking System",
  author="Yaniv Rubinpur",
  school="Tel Aviv University",
  year=2021,
  localurl="https://www.tau.ac.il/%7Estoledo/Pubs/yaniv-rubinpur-msc.pdf",
  url="https://tau.primo.exlibrisgroup.com/permalink/972TAU_INST/5i0q6a/alma9933250988504146",  
}

@article {ToledoScience,
        author = {Toledo, Sivan and Shohami, David and Schiffner, Ingo and Lourie, Emmanuel and Orchan, Yotam and Bartan, Yoav and Nathan, Ran},
        title = {Cognitive map-based navigation in wild bats revealed by a new high-throughput tracking system},
        volume = {369},
        number = {6500},
        pages = {188--193},
        year = {2020},
        doi = {10.1126/science.aax6904},
        xurl = {https://science.sciencemag.org/content/369/6500/188},
        xeprint = {https://science.sciencemag.org/content/369/6500/188.full.pdf},
        journal = {Science},
}



\end{adjustwidth}{}
\makeatletter
\ifdefined\cref@old@label
  \let\label\cref@old@label
\fi
\makeatother
\end{document}